\documentclass[acmtog,nonacm]{acmart}

\usepackage{amsmath}
\usepackage{mathtools}
\usepackage{booktabs}
\usepackage{multirow}
\usepackage{algorithm}
\usepackage{algpseudocode}

\newcommand{\R}{\mathbb{R}}
\newcommand{\SOtwo}{\mathrm{SO}(2)}
\newcommand{\Tr}{\operatorname{tr}}
\newcommand{\diag}{\operatorname{diag}}
\newcommand{\asinh}{\operatorname{asinh}}

\title{NePO: Matrix-Free Multilevel Preconditioning and Learned Optimization for Injective Surface Parameterization}

\author{Leyi Zhu}
\affiliation{%
  \institution{Independent Researcher}
  \country{USA}
}

\begin{abstract}
Standard low-distortion surface parameterization solvers such as SLIM and Composite Majorization rely on CPU sparse direct factorizations, whose fill-in scales superlinearly with mesh resolution ($O(N^{1.5}\text{--}N^2)$). Matrix-free GPU alternatives---including diagonal Newton steps, L-BFGS, and 1-hop graph neural optimizers---execute in $O(N)$ time per iteration, but converge slowly on curved surfaces because Tutte-collapsed triangles create severe local stiffness jumps ($\sim 10^{16}$) while 1-hop stencils diffuse low-frequency error slowly across large mesh diameters.

We study a matrix-free multilevel framework built around two complementary components: (1) a \textbf{seam-triangle diagonal Galerkin BPX preconditioner}, and (2) \textbf{NePO} (\emph{Neural Parameterization Optimizer}), an unsupervised learned multigrid optimizer trained solely on small synthetic grids ($14\times 14$ to $38\times 38$, $\le 2.7\text{K}$ faces). Under piecewise-constant cluster prolongation $P_\ell$, translation invariance of finite-element gradients cancels every interior triangle, so the exact $2\times 2$ block diagonal of $P_\ell^T H_{\mathrm{FEM}} P_\ell$ across all hierarchy levels reduces to $O(F)$ scatter additions over seam triangles alone, reusing fine-level SVDs with zero sparse matrices and zero interior cluster shear. Paired with median-scale $H^{-1/2}$ whitening, radial $\asinh$ compression, $\SOtwo$-equivariant V-cycle blocks, per-vertex inversion truncation (\emph{Local-LIT}), and directional boundary truncation (\emph{Planar-DAT}), a $113.7\text{K}$-parameter model trained in $823\text{ s}$ generalizes zero-shot across unseen real meshes, ARAP distortion, and foldover untangling.

We evaluate both classical and learned instantiations of this framework against C++ sparse direct solvers---both \texttt{libigl} SLIM (Eigen \texttt{SimplicialLDLT}) and multithreaded supernodal Apple Accelerate METIS Cholesky---as well as GPU matrix-free Projected Newton--PCG (\texttt{PN-PCG}) with block-Jacobi and Van\v{e}k smoothed-aggregation (\texttt{SA-BPX}) preconditioners across $5$ core real surfaces, synthetic scaling from $1\text{K}$ to $250\text{K}$ faces, and $240$ unseen external meshes ($236$ free-boundary surfaces up to $268.7\text{K}$ faces plus $4$ fixed-boundary untangling disks). While multithreaded supernodal CPU Cholesky remains fastest in wall-clock time on 2D disks up to $250\text{K}$ faces, within the matrix-free GPU family our seam-triangle BPX preconditioner beats both \texttt{Jacobi} ($1.7\times\text{--}3.4\times$ faster T2T; $7\times$ lower PCG residual at $250\text{K}$) and \texttt{SA-BPX} ($1.2\times\text{--}3.2\times$ faster across all $10/10$ core and scaling benchmarks; $7\times$ lower residual near the \emph{Bunny} singularity), while keeping outer Newton iterations nearly flat ($4\text{--}6$ up to $250\text{K}$). Single-pass \texttt{NePO-Multi} is slower than \texttt{PN-PCG (Seam-BPX)} and direct solvers on smooth meshes, but outperforms all single-pass matrix-free baselines across $26$ classic models (median $1.001\times$ SLIM) and $200$ meshes from \citet{liu2018progressive} ($0\%$ NaN vs.\ $16\%$ NaN for unlearned BPX; median $1.035\times$ SLIM when $E_0 < 100$), and achieves $15\times$ lower distortion than line-searched \texttt{PN-PCG} on the strongly singular \emph{Bunny} mesh where applying Local-LIT directly to coupled Newton steps stalls.

Project page and interactive demo: \url{https://zlyfunction.github.io/nepo/}. Code: \url{https://github.com/zlyfunction/nepo}. Developed in collaboration with Google Gemini.
\end{abstract}


\begin{teaserfigure}
  \centering
  \includegraphics[width=\textwidth]{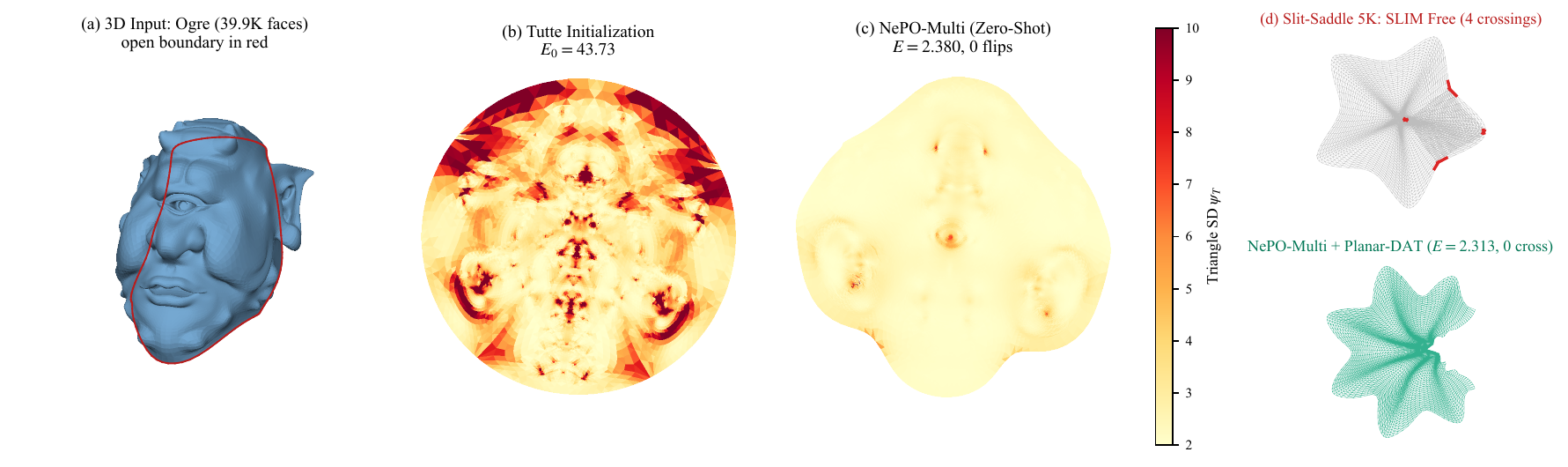}
  \caption{Zero-shot matrix-free parameterization with \textbf{NePO-Multi} ($113.7\text{K}$ parameters, trained unsupervised on synthetic grids $\le 2.7\text{K}$ faces). \textbf{(a)} Unseen 3D \emph{Ogre} surface ($39.9\text{K}$ faces, boundary in red). \textbf{(b)} Flip-free Tutte initialization ($E_0 = 43.73$) exhibits strong area compression near the horns, ears, and snout. \textbf{(c)} After $200$ GPU V-cycle steps, NePO-Multi reaches $E = 2.380$ with $0$ flipped triangles, close to C++ \texttt{libigl} SLIM ($2.336$). \textbf{(d)} On an unseen non-convex \emph{Slit-Saddle} ($5\text{K}$ faces), unconstrained SLIM self-intersects $4$ times, whereas NePO-Multi with cubic boundary repulsion and 2D \emph{Planar-DAT} maintains $0$ flips and $0$ boundary crossings without an ambient scaffold mesh ($E_{\mathrm{SD}} = 2.313$).}
  \Description{Four-panel teaser comparing the 3D Ogre mesh, Tutte distortion map, NePO-Multi zero-shot UV map, and Slit-Saddle 5K global bijectivity against SLIM.}
  \label{fig:teaser}
\end{teaserfigure}

\begin{document}

\maketitle

\section{Introduction}
\label{sec:intro}

Discrete surface parameterization maps a 3D triangle mesh to the plane with minimal isometric distortion while preserving local orientation ($\det J_T > 0$) and avoiding global boundary overlaps. Starting from a flip-free convex embedding~\cite{tutte1963draw,floater1997parametrization}, modern pipelines minimize distortion barriers such as the Symmetric Dirichlet energy~\cite{smith2015bijective,rabinovich2017scalable}. Majorized second-order solvers---including SLIM~\cite{rabinovich2017scalable}, AQP~\cite{kovalsky2016accelerated}, AKVF~\cite{claici2017isometry}, Composite Majorization~\cite{shtengel2017geometric}, and Blended Cured Quasi-Newton~\cite{zhu2018blended}---achieve high reliability by solving a sparse linear system via direct Cholesky factorization at each step. On meshes of moderate size, C++ Cholesky implementations (e.g., \texttt{libigl} with Eigen \texttt{SimplicialLDLT} and symbolic reuse) are difficult to beat in wall-clock time. However, sparse fill-in causes factorization cost and memory to grow superlinearly ($O(N^{1.5}\text{--}N^2)$), motivating matrix-free GPU alternatives for large-scale or GPU-resident workflows.

Purely matrix-free iterative methods---such as diagonal Newton steps, L-BFGS, or 1-hop graph neural optimizers~\cite{zhou2026nedo}---operate in $O(N)$ work per step on GPUs, but face two well-known geometric difficulties in surface parameterization:
\begin{enumerate}
  \item \textbf{Severe local stiffness anisotropy.} Under Symmetric Dirichlet distortion $\psi_{\mathrm{SD}}(J) = \frac{1}{2}(\|J\|_F^2 + \|J^{-1}\|_F^2)$, a Tutte-collapsed tip with $\sigma_2 \approx 10^{-4}$ yields Hessian entries near $10^{16}$, whereas smooth regions sit near $10^2$. Global RMS gradient scaling~\cite{zhou2026nedo} is dominated by singular vertices, and global backtracking line search halts the entire mesh whenever one tip nears inversion.
  \item \textbf{Elliptic diameter bottleneck.} Low-frequency unfolding couples displacements across the $O(N^{1/2})$ mesh diameter. Purely local 1-hop updates damp high-frequency wrinkles quickly while leaving smooth global modes stalled.
\end{enumerate}

In this paper, we address both issues within a unified matrix-free multilevel framework. Our first ingredient is an algebraic observation from piecewise-constant aggregation~\cite{vanek1996algebraic}: when vertices are partitioned into clusters and each cluster translates rigidly in 2D, every triangle lying strictly inside a cluster undergoes zero deformation. Consequently, the exact $2\times 2$ block diagonal of the coarsened Hessian $P_\ell^T H_{\mathrm{FEM}} P_\ell$ depends solely on triangles straddling cluster seams (Lemma~\ref{lem:seam_galerkin}). This yields an $O(F)$ matrix-free diagonal Galerkin BPX preconditioner~\cite{bramble1990parallel} that reuses fine-level SVDs, avoids smoothed-prolongation shear near collapsed triangles, and plugs directly into both classical GPU Projected Newton--PCG (\texttt{PN-PCG}) and learned neural optimizers.

Our second ingredient is \textbf{NePO-Multi}, an unsupervised $113.7\text{K}$-parameter learned multigrid optimizer built around this preconditioner. NePO-Multi combines median-scale $H^{-1/2}$ whitening, radial $\asinh$ compression, $\SOtwo$-equivariant V-cycle message passing, per-vertex inversion truncation (\emph{Local-LIT}), and directional boundary truncation (\emph{Planar-DAT}). Unlike learned AMG methods that train GNNs to predict linear prolongation weights for linear SPD PDEs~\cite{greenfeld2019learning,luz2020learning}, NePO keeps the rigid-cluster prolongation fixed and learns nonlinear, inversion-safe hyperelastic updates directly from unsupervised energy rollouts on tiny synthetic meshes ($\le 2.7\text{K}$ faces).

To evaluate these designs fairly, we benchmark against two C++ sparse Cholesky baselines---\texttt{libigl} SLIM (Eigen \texttt{SimplicialLDLT}) and multithreaded supernodal Apple Accelerate METIS Cholesky---and three GPU matrix-free \texttt{PN-PCG} preconditioners (\texttt{Jacobi}, Van\v{e}k \texttt{SA-BPX}, and our \texttt{Seam-BPX}) on matched-energy time-to-target (T2T) and Krylov PCG residual decay, alongside an unbiased external test across $240$ unseen meshes from public SIGGRAPH benchmarks. Our findings delineate the exact strengths and operating boundaries of both instantiations:
\begin{itemize}
  \item \textbf{Matrix-free seam-triangle BPX in GPU \texttt{PN-PCG}:} Across all $10/10$ core real and resolution-scaling benchmarks, our $O(F)$ seam-triangle diagonal BPX preconditioner beats matrix-free Van\v{e}k smoothed aggregation (\texttt{SA-BPX}) by $1.2\times\text{--}3.2\times$ in T2T ($7\times$ lower PCG residual on singular \emph{Bunny}), accelerates \texttt{Jacobi} by $1.7\times\text{--}3.4\times$ on smooth/large meshes ($7\times$ lower residual at $250\text{K}$), and keeps outer Newton iterations nearly flat ($4\text{--}6$ from $1\text{K}$ to $250\text{K}$). While multithreaded supernodal CPU Cholesky (\texttt{Accelerate METIS}) remains fastest on 2D disks up to $250\text{K}$ faces ($0.46\text{ s}$ at $100\text{K}$, $0.80\text{ s}$ at $250\text{K}$), \texttt{Seam-BPX} overtakes non-supernodal \texttt{libigl SimplicialLDLT} at $100\text{K}$ ($1.35\text{ s}$ vs.\ $1.51\text{ s}$) with $O(F)$ memory and zero sparse assembly.
  \item \textbf{Learned single-pass \texttt{NePO-Multi}:} On smooth surfaces, eager-PyTorch \texttt{NePO-Multi} requires more iterations as resolution grows ($7\to 108$ from $1\text{K}$ to $100\text{K}$) and trails direct solvers and \texttt{PN-PCG (Seam-BPX)} in T2T. On strongly singular maps (\emph{Bunny} $18.6\text{K}$, $E_0 = 2.87\times 10^5$), however, both line-searched \texttt{PN-PCG} ($107.9$) and \texttt{PN-PCG + Local-LIT} ($3.06\times 10^5$) stall, whereas \texttt{NePO-Multi} reaches $E = 7.03$ ($15\times$ lower than line-searched \texttt{PN-PCG}, $5.4\times$ lower than unlearned \texttt{ExactGalBPX+LIT}). Across $26$ classic 3D models and $200$ meshes from \citet{liu2018progressive}, it outperforms all single-pass matrix-free baselines and eliminates the $16\%$ NaN divergence rate of unlearned BPX, while transferring zero-shot to ARAP distortion, foldover untangling, and boundary-bijective parameterization.
\end{itemize}

\section{Related Work}
\label{sec:related}

\paragraph{Discrete Surface Parameterization.}
Fixed-boundary convex embeddings~\cite{tutte1963draw,floater1997parametrization,floater2003mean} initialize flip-free maps on disks, while conformal methods~\cite{levy2002least,hormann2000mips} allow area distortion on curved regions. Isometric distortion energies such as ARAP~\cite{liu2008local} and Symmetric Dirichlet~\cite{smith2015bijective} have been minimized using reweighted sparse solves (SLIM~\cite{rabinovich2017scalable}), accelerated quadratic proxies (AQP~\cite{kovalsky2016accelerated}), kinetic preconditioning~\cite{claici2017isometry}, Composite Majorization~\cite{shtengel2017geometric}, Blended Cured Quasi-Newton~\cite{zhu2018blended}, and Anderson acceleration~\cite{peng2018anderson}. For extreme Tutte distortion or tangled initializations, Progressive Parameterizations~\cite{liu2018progressive}, Progressive Embedding~\cite{shen2019progressive}, lifted-simplex untangling~\cite{du2020lifting}, and regularized determinant barriers~\cite{garanzha2021foldover} provide specialized homotopy or refinement strategies. Our analytical SVD Hessian eigensystems follow \citet{smith2015bijective} and the closed-form isotropic framework of \citet{smith2019analytic}. Whereas the above direct solvers rely on CPU sparse factorizations, we study matrix-free GPU preconditioning and learned iteration.

\paragraph{Multigrid and Learned Multigrid.}
Multilevel preconditioners---including additive BPX~\cite{bramble1990parallel}, smoothed-aggregation AMG~\cite{vanek1996algebraic}, intrinsic surface multigrid~\cite{liu2021surface}, Galerkin multigrid for deformables~\cite{xian2019scalable}, and GPU Multilevel Additive Schwarz (MAS)~\cite{wu2022gpu}---accelerate elliptic PDEs and elasticity in $O(N)$ work. In GPU simulation, Chebyshev~\cite{wang2015chebyshev} and colored Gauss--Seidel~\cite{fratarcangeli2016vivace} smoothers avoid direct factorizations. Recent work learns AMG prolongation or multigrid parameters with neural networks~\cite{greenfeld2019learning,katrutsa2020black,luz2020learning}, generalizing from small to large linear SPD problems. Unlike those linear-PDE approaches, hyperelastic distortion optimization requires nonlinear, inversion-safe steps across $10^{16}$ stiffness jumps; we therefore keep piecewise-constant prolongation fixed (avoiding smoothed-prolongation shear) and learn nonlinear V-cycle updates atop an exact seam-triangle diagonal Galerkin preconditioner.

\paragraph{Global Bijectivity.}
Local injectivity ($\det J_T > 0$) does not prevent non-adjacent boundary arcs from overlapping. \citet{smith2015bijective} enforce free-boundary global bijectivity directly via a boundary repulsion barrier and line-searched boundary collision checks (without a scaffold). \citet{jiang2017simplicial} instead surround the UV domain with an ambient triangulated scaffold updated via dynamic remeshing, later accelerated by \citet{su2020efficient}. Contact-barrier formulations in simulation~\cite{li2020incremental,fang2021guaranteed} pair $C^2$ barriers with continuous collision detection (CCD). Our 2D \emph{Planar-DAT} adapts the directional adaptive truncation of \citet{zhou2026nedo} to planar boundaries, offering a per-vertex alternative to both global line-search barriers~\cite{smith2015bijective} and scaffold remeshing~\cite{jiang2017simplicial}.

\paragraph{Neural Surfaces and Learned Iterative Optimizers.}
Per-shape neural parameterizations~\cite{groueix2018papier,morreale2021neural} fit coordinate MLPs without hard flip-free guarantees. Learning-to-optimize methods~\cite{andrychowicz2016learning,li2017learning} and graph dynamics models~\cite{pfaff2021learning} generalize across instances. Most closely related is \textbf{NeDO}~\cite{zhou2026nedo}, an unsupervised 1-hop GNN optimizer with DAT truncation for 3D elastodynamics. Directly adapting NeDO to 2D parameterization (\texttt{NeDO2D}) struggles with singular Symmetric Dirichlet Hessians and large mesh diameters; NePO extends this paradigm with median $H^{-1/2}$ whitening, strict $\SOtwo$ equivariance, and seam-triangle multilevel preconditioning.

\section{Discrete Formulation and Local SPD Geometry}
\label{sec:math}

\subsection{Kinematics and Distortion Energies}
Let $\mathcal{M} = (\mathcal{V}, \mathcal{F})$ be a manifold triangle mesh with Euler characteristic $\chi = |\mathcal{V}| - |\mathcal{E}| + |\mathcal{F}| = 1$ (obtained directly or by cutting a closed genus-$0$ surface along a simple diameter edge path). We scale 3D vertex positions $V \in \R^{N\times 3}$ so total rest area satisfies $\sum_{T\in\mathcal{F}} A_T^0 = 1$. Embedding each triangle $T = (v_0, v_1, v_2)$ in a local orthonormal 2D rest frame defines $D_m = [x_1 - x_0,\; x_2 - x_0] \in \R^{2\times 2}$. Given UV coordinates $U \in \R^{N\times 2}$, the piecewise-constant deformation gradient is
\begin{equation}
  J_T(U) = [u_1 - u_0,\; u_2 - u_0] D_m^{-1} = \sum_{a=0}^{2} u_a w_{T,a}^T,
  \label{eq:defgrad}
\end{equation}
where $w_{T,1}, w_{T,2} \in \R^2$ are the columns of $D_m^{-T}$ and $w_{T,0} = -(w_{T,1} + w_{T,2})$, satisfying $\sum_{a=0}^2 w_{T,a} = \mathbf{0}$ by translation invariance.

Using the signed 2D SVD $J_T = U_T \diag(\sigma_{T,1}, \sigma_{T,2}) V_T^T$ ($U_T, V_T \in \SOtwo$, $\sigma_{T,1} \ge |\sigma_{T,2}|$)~\cite{smith2015bijective}, we evaluate $E(U) = \sum_{T\in\mathcal{F}} A_T^0 \psi(J_T)$ for three energies:
\begin{itemize}
  \item \textbf{Symmetric Dirichlet (SD)} ($\det J_T > 0$):
  \begin{equation}
    \psi_{\mathrm{SD}}(J_T) = \frac{1}{2}\big(\|J_T\|_F^2 + \|J_T^{-1}\|_F^2\big) = \frac{1}{2}\sum_{k=1}^2 \big(\sigma_{T,k}^2 + \sigma_{T,k}^{-2}\big),
  \end{equation}
  attaining its global minimum $2.0$ on rigid $\SOtwo$ maps.
  \item \textbf{ARAP:} $\psi_{\mathrm{ARAP}}(J_T) = \frac{1}{2}\sum_{k=1}^2 (\sigma_{T,k} - 1)^2$.
  \item \textbf{Garanzha Untangling}~\cite{garanzha2021foldover} (defined for $d_T = \det J_T \le 0$):
  \begin{equation}
    \psi_{\mathrm{unt}}(J_T; \epsilon, \theta) = \frac{(1 - \theta)\|J_T\|_F^2 + \theta(1 + d_T^2)}{2\chi_\epsilon(d_T)}, \quad \chi_\epsilon(d) = \frac{d + \sqrt{d^2 + \epsilon^2}}{2}.
  \end{equation}
\end{itemize}

\subsection{Analytic SPD Corner Hessians and Whitening}
Following \citet{smith2019analytic} and \citet{shtengel2017geometric}, the $4\times 4$ Hessian $\nabla_{J_T}^2 \psi$ of any isotropic 2D energy diagonalizes analytically in the SVD eigen-frame $\{Q_1, Q_2, Q_{\mathrm{T}}, Q_{\mathrm{L}}\}$ (two stretch modes, twist, and flip). Clamping eigenvalues to $\lambda_m^+ = \max(\lambda_m, \epsilon_{\mathrm{spd}})$ ($\epsilon_{\mathrm{spd}} = 10^{-8}$, singular value floor $10^{-7}$ in FP32) guarantees positive semidefiniteness. Pulling back to triangle corner $a \in \{0, 1, 2\}$ yields the $2\times 2$ SPD block
\begin{equation}
  B_{T,a} = A_T^0 \sum_{m=1}^{4} \lambda_m^+ (Q_m w_{T,a})(Q_m w_{T,a})^T \in \R^{2\times 2}_{\succeq 0},
  \label{eq:corner_hess}
\end{equation}
which scatters into vertex diagonal blocks $H_i = \sum_{(T,a)\ni i} B_{T,a} + H_i^{\mathrm{bnd}}$, where $H_i^{\mathrm{bnd}}$ adds optional boundary repulsion curvature.

To whiten gradients without iterative eigensolvers or FP32 overflow at $H_i \sim 10^{24}$, we compute closed-form Cayley--Hamilton square roots after trace normalization: $\hat{H}_i = H_i + (\mu_{\mathrm{abs}} + \mu_{\mathrm{rel}} \Tr H_i) I_2$, $s_i = \frac{1}{2}\Tr \hat{H}_i$, $\bar{H}_i = \hat{H}_i / s_i$ ($\mu_{\mathrm{abs}} = 10^{-10}, \mu_{\mathrm{rel}} = 10^{-6}$ fine; $10^{-6}, 10^{-5}$ coarse). Setting $\delta_i = \sqrt{\det \bar{H}_i}$ and $\tau_i = \sqrt{\Tr \bar{H}_i + 2\delta_i}$,
\begin{equation}
  H_i^{1/2} = \frac{\sqrt{s_i}}{\tau_i}(\bar{H}_i + \delta_i I_2), \qquad
  H_i^{-1/2} = \frac{1}{\sqrt{s_i}\,\tau_i\delta_i}\big((\Tr\bar{H}_i) I_2 - \bar{H}_i + \delta_i I_2\big).
\end{equation}

\section{Seam-Triangle Multilevel Preconditioning and NePO}
\label{sec:method}

\subsection{Why Smoothed Prolongation Fails Near Singularities}
Smoothed-aggregation AMG~\cite{vanek1996algebraic} and intrinsic surface multigrid~\cite{liu2021surface} average prolonged displacements across neighbor edges ($\tilde{u}_i = \frac{1}{2} u_i + \frac{1}{2} \bar{u}_{\mathcal{N}(i)}$). On non-uniform Symmetric Dirichlet distortion, this averaging mixes soft-region displacements ($H \sim 10^2$) into adjacent Tutte-collapsed tips ($\det J_T \approx 10^{-8}$, $H \sim 10^{16}$), inducing severe shear and triggering heavy step clipping ($>80\%$ safeguards on \emph{Bunny} in early prototypes). Keeping coarse prolongation strictly piecewise-constant avoids interior shear altogether.

\subsection{Matrix-Free Seam-Triangle Coarse Diagonal}
\label{sec:galerkin_theorem}
We build a hierarchy of disjoint vertex clusters $\mathcal{C}_\ell = \{C_{\ell,0}, \dots, C_{\ell, N_\ell - 1}\}$ ($\ell = 1,\dots,L$, $L \le 5$) once per mesh via parallel greedy MIS-1 aggregation~\cite{vanek1996algebraic} ($\sim 5.5\times$ coarsening per level). Let $P_\ell \in \R^{2N \times 2N_\ell}$ denote the piecewise-constant prolongation $(P_\ell u_\ell)_i = u_{\ell, c_\ell(i)}$. Because every vertex in cluster $c$ translates identically, triangles lying strictly inside $c$ undergo zero strain.

\begin{lemma}[Matrix-Free Seam-Triangle Coarse Diagonal]
\label{lem:seam_galerkin}
Let $H_{\mathrm{FEM}} = \sum_{T\in\mathcal{F}} A_T^0 (W_T^T \mathcal{H}_T^+ W_T)$ be the full SPD-projected FEM Hessian, where $W_T = [w_{T,0}^T,\, w_{T,1}^T,\, w_{T,2}^T] \otimes I_2$. Under piecewise-constant prolongation $P_\ell$, the exact $2\times 2$ block diagonal of the Galerkin coarse operator $H_\ell = P_\ell^T H_{\mathrm{FEM}} P_\ell$ is
\begin{equation}
  (H_\ell)_{cc} = \sum_{T \in \mathcal{F}_{\mathrm{seam}}(\ell)} \mathbb{I}_{c \in c_\ell(T)} \, B_{T, a^*(T,c)},
  \label{eq:seam_theorem}
\end{equation}
where interior triangles ($c_\ell(v_0) = c_\ell(v_1) = c_\ell(v_2)$) contribute zero, two-cluster seam triangles ($c_\ell(v_a) = c_\ell(v_b) \neq c_\ell(v_d)$) scatter the opposite corner block $B_{T,d}$ of Eq.~\eqref{eq:corner_hess} to both clusters $c_\ell(v_a)$ and $c_\ell(v_d)$, and three-cluster triangles scatter $B_{T,a}$ to $c_\ell(v_a)$ for each $a \in \{0,1,2\}$.
\end{lemma}

\begin{figure*}[t]
  \centering
  \includegraphics[width=0.93\textwidth]{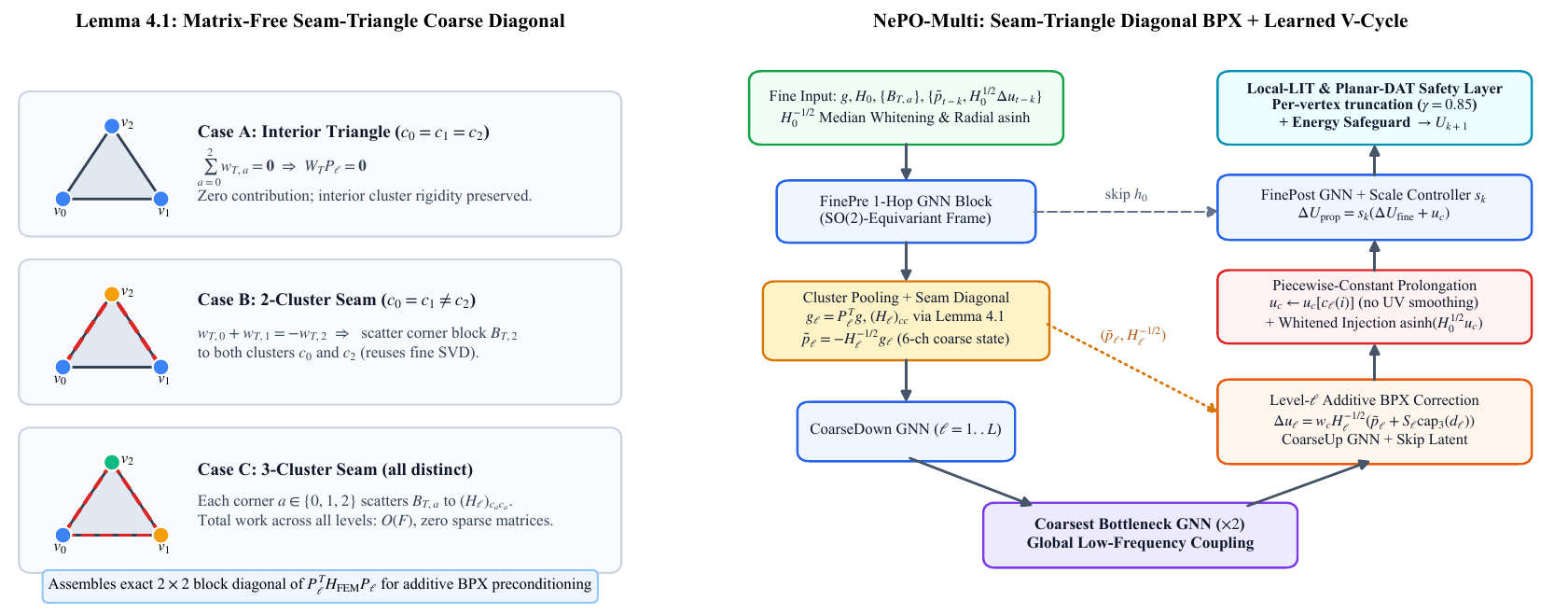}
  \caption{\textbf{Left:} Lemma~\ref{lem:seam_galerkin}: under piecewise-constant prolongation $P_\ell$, interior triangles vanish identically, 2-cluster seam triangles scatter the opposite corner block $B_{T,d}$ to both clusters, and 3-cluster triangles scatter per-corner blocks in $O(F)$ time. \textbf{Right:} The \textbf{NePO-Multi} V-cycle combines fine $H_0^{-1/2}$ median whitening, $\SOtwo$-equivariant GNN blocks, seam-triangle diagonal BPX updates, piecewise-constant prolongation, fine-whitened injection, Local-LIT / Planar-DAT truncation, and an energy safeguard.}
  \Description{Schematic illustrating the three triangle cases of Lemma 4.1 and the full NePO-Multi GNN V-cycle pipeline.}
  \label{fig:architecture}
\end{figure*}

\begin{proof}
Substituting $(P_\ell u_\ell)_i = u_{\ell, c_\ell(i)}$ into Eq.~\eqref{eq:defgrad} gives $J_T(P_\ell u_\ell) = \sum_{a=0}^2 u_{\ell, c_\ell(v_a)} w_{T,a}^T$. Partitioning triangles into three cases (Figure~\ref{fig:architecture}, left): (A) if $c_0 = c_1 = c_2 = c$, then $\sum_{a=0}^2 w_{T,a} = \mathbf{0}$ yields $W_T P_\ell = \mathbf{0}$; (B) if $c_a = c_b = c \neq c_d = c'$, then $w_{T,a} + w_{T,b} = -w_{T,d}$ gives $J_T(P_\ell u_\ell) = (u_{\ell,c'} - u_{\ell,c}) w_{T,d}^T$, whose second derivative produces the identical block $B_{T,d}$ on both $(H_\ell)_{cc}$ and $(H_\ell)_{c'c'}$; (C) if $c_0, c_1, c_2$ are distinct, no columns of $P_\ell$ merge, leaving fine corner blocks $B_{T,0}, B_{T,1}, B_{T,2}$ at clusters $c_0, c_1, c_2$. Summing over $T \in \mathcal{F}$ (plus $\sum_{i\in c} H_i^{\mathrm{bnd}}$ for boundary barriers) gives Eq.~\eqref{eq:seam_theorem}.
\end{proof}

\paragraph{Preconditioner Properties.}
Note that Eq.~\eqref{eq:seam_theorem} extracts the \emph{block diagonal} of $P_\ell^T H_{\mathrm{FEM}} P_\ell$, forming a matrix-free block-Jacobi / additive BPX preconditioner $M_{\mathrm{BPX}}^{-1} = H_0^{-1} + w_c \sum_{\ell=1}^L P_\ell H_\ell^{-1} P_\ell^T$ rather than a dense coarse Galerkin solve. Assembling all $L$ levels requires $O(F)$ scatter additions reusing fine-level blocks $\{B_{T,a}\}$ with zero extra SVDs. Because each $H_\ell$ is SPD, the unlearned operator $M_{\mathrm{BPX}}^{-1}$ is strictly SPD and yields a variational descent direction $-M_{\mathrm{BPX}}^{-1} g$ with zero interior cluster shear. When a learned residual $d_\ell$ is added inside NePO-Multi below, guaranteed descent is no longer automatic and is enforced by Local-LIT and an energy safeguard.

\subsection{Median-Scale Whitening and \texorpdfstring{$\SOtwo$}{SO(2)} Equivariance}
To prevent singular tips from swamping smooth vertices, we whiten gradients per vertex via $H_i^{-1/2}$ and compress magnitudes radially around the median norm:
\begin{align}
  \tilde{p}_i &= -H_i^{-1/2} g_i, \qquad
  S_{\mathrm{white}} = \operatorname{median}_{i:\|\tilde{p}_i\| > 10^{-12}} \|\tilde{p}_i\|_2, \nonumber\\
  \Phi(v; S) &= \frac{v}{\|v\|_2} \asinh\!\left(\frac{\|v\|_2}{S}\right).
\end{align}
Near typical vertices ($\|\tilde{p}_i\| \approx S_{\mathrm{white}}$), $\Phi$ is approximately linear, while extreme outliers ($\sim 10^4 S_{\mathrm{white}}$) compress logarithmically to $\approx 9.9$. Each fine vertex receives $20$ input channels ($k_{\mathrm{his}} = 3$):
\begin{itemize}
  \item \emph{Whitened directions (8 ch):} current $\Phi(\tilde{p}_i; S_{\mathrm{white}})$ and three prior whitened directions $\Phi(\tilde{p}_i^{(t-k)}; S_{\mathrm{white}})$.
  \item \emph{Applied step history (6 ch):} three prior whitened displacements $\Phi(H_i^{1/2}\Delta u_i^{(t-k)}; s_{\mathrm{eff}})$.
  \item \emph{Local stiffness invariants (4 ch):} unit gradient $g_i/\|g_i\|_2$, relative log-trace $\tfrac{1}{6}\log_{10}(\Tr H_i / m_H)$ ($m_H = \operatorname{med}_j \Tr H_j$), and local log-condition $\tfrac{1}{6}\log_{10}\kappa(H_i)$.
  \item \emph{Boundary and truncation flags (2 ch):} boundary indicator and previous Local-LIT scaling factor.
\end{itemize}
Predicted residual vectors pass through a smooth radial cap $\operatorname{cap}_C(d) = \frac{d}{\|d\|_2} C \tanh(\|d\|_2 / C)$ ($C = 6.0$ at level $0$, $C = 3.0$ at coarse levels $\ell \ge 1$).

Under any UV rotation $U' = U Q^T$ ($Q \in \SOtwo$), $g_i' = Q g_i$ and $(H_i')^{\pm 1/2} = Q H_i^{\pm 1/2} Q^T$. Because $\Phi$, $\operatorname{cap}_C$, $\Tr H_i$, and $\kappa(H_i)$ depend only on norms and matrix invariants, rotating input vectors into a canonical frame via $Q^T$ before MLP/GNN layers and back via $Q$ afterward preserves exact $\SOtwo$ equivariance ($dU(U Q^T) = dU(U) Q^T$) across all levels.

\subsection{The Learned Multilevel V-Cycle (\textbf{NePO-Multi})}
\label{sec:nepo_arch}
Figure~\ref{fig:architecture} (right) and Algorithm~\ref{alg:nepo} summarize \textbf{NePO-Multi} ($113.7\text{K}$ parameters, hidden width $56$, MLP expansion $2$). After fine encoding and a 1-hop \texttt{FinePre} GNN block, latent features pool by cluster mean down levels $\ell = 1,\dots,L$, concatenate with $6$ coarse seam-diagonal features ($\Phi(\tilde{p}_\ell; S_\ell)$, unit coarse gradient, coarse log-trace, and coarse log-condition), and pass through \texttt{CoarseDown} plus two \texttt{CoarseBottleneck} blocks.

On the upward pass ($\ell = L \to 1$), each level predicts a bounded residual $\operatorname{cap}_3(d_\ell)$, pulls it back into UV coordinates via its seam-diagonal stiffness $H_\ell^{-1/2}$, and accumulates an additive BPX update weighted by a single learnable scalar $w_c \in (0.05, 1.0)$ (initialized at $0.500$, converging to $0.521$):
\begin{align}
  \Delta u_\ell &= w_c \, H_\ell^{-1/2} \big(\tilde{p}_\ell + S_\ell \operatorname{cap}_3(d_\ell)\big), \nonumber\\
  u_c &\leftarrow (u_c + \Delta u_\ell)[c_\ell(\cdot)].
\end{align}
The coarse displacement $u_c$ prolongs piecewise-constantly with no UV smoothing. At level $0$, we re-whiten it as $\Phi(H_0^{1/2} u_c; S_{\mathrm{white}})$ and inject it into \texttt{FinePost} so the fine GNN smooths seam jumps without shearing stiff elements. Finally, \texttt{FinePost} predicts fine residual $d_0$ and a global log-step $l_{\mathrm{pred}} \in [-2.0, 1.4]$, giving $s_k = 0.5\exp(l_{\mathrm{pred}})$ and proposal
\[
  \Delta U_{\mathrm{prop}} = s_k \Big(H_0^{-1/2}\big(\tilde{p}_0 + S_{\mathrm{white}}\operatorname{cap}_6(d_0)\big) + u_c\Big).
\]

\begin{algorithm}[t]
\caption{One Matrix-Free \textbf{NePO-Multi} Step}
\label{alg:nepo}
\begin{algorithmic}[1]
\Require Disk mesh $\mathcal{M}$, current $U_k$, history state $\mathcal{S}_k$, repulsion flag
\State Evaluate $E(U_k)$, gradient $g$, fine blocks $H_0$, and corner blocks $\{B_{T,a}\}$
\State Compute $H_0^{\pm 1/2}$, $\tilde{p}_0 = -H_0^{-1/2} g$, median scale $S_{\mathrm{white}}$, fine features $f_0$
\State $h_0 \leftarrow \mathrm{FinePre}(\mathrm{Enc}(f_0))$
\For{$\ell = 1, \dots, L$} \Comment{$O(F)$ seam-diagonal assembly + pooling}
  \State $g_\ell \leftarrow P_\ell^T g_{\ell-1}$; assemble $H_\ell$ via Eq.~\eqref{eq:seam_theorem} on seam indices
  \State Compute $H_\ell^{-1/2}$, $\tilde{p}_\ell$, $S_\ell$, and coarse features $f_\ell$
  \State $h_\ell \leftarrow \mathrm{CoarseDown}(\mathrm{Pool}(h_{\ell-1}) + W_{\mathrm{in}} f_\ell)$
\EndFor
\State $h_L \leftarrow \mathrm{Bottleneck}^2(h_L)$; \; $u_c \leftarrow \mathbf{0}$
\For{$\ell = L, \dots, 1$} \Comment{Piecewise-constant BPX prolongation}
  \State $\Delta u_\ell \leftarrow w_c H_\ell^{-1/2}(\tilde{p}_\ell + S_\ell \operatorname{cap}_3(d_\ell))$
  \State $u_c \leftarrow (u_c + \Delta u_\ell)[c_\ell(\cdot)]$; \; $h \leftarrow h_{\ell-1} + W_{\mathrm{p}}\mathrm{LN}(h_\ell[c_\ell(\cdot)])$
  \State \textbf{if} $\ell > 1$ \textbf{then} $h \leftarrow \mathrm{CoarseUp}(h)$ \textbf{else} $h \leftarrow \mathrm{FinePost}(h + W_{\mathrm{c2f}}\Phi(H_0^{1/2} u_c; S_{\mathrm{white}}))$
\EndFor
\State $\Delta U_{\mathrm{prop}} \leftarrow s_k \big(H_0^{-1/2}(\tilde{p}_0 + S_{\mathrm{white}}\operatorname{cap}_6(d_0)) + u_c\big)$ (zero-centered or pinned)
\State $\Delta U_{\mathrm{safe}} \leftarrow \mathrm{PlanarDAT\text{-}and\text{-}LocalLIT}(U_k, \Delta U_{\mathrm{prop}})$ \Comment{0 flips, 0 crossings}
\State Safeguard: if $E(U_k + \Delta U_{\mathrm{safe}}) > 1.05 E_k$, halve up to $4\times$ or fall back to $0.5 H_0^{-1} g$
\State \textbf{return} $U_{k+1} = U_k + \Delta U_{\mathrm{safe}}$ and updated $\mathcal{S}_{k+1}$
\end{algorithmic}
\end{algorithm}

\section{Safety Truncation and Unsupervised Training}
\label{sec:safety}

\subsection{Local-LIT: Per-Vertex Inversion Truncation}
Global backtracking line search scales the entire mesh by $t_{\min} \ll 1$ whenever a single distorted triangle approaches inversion. We instead damp steps locally via \textbf{Local-LIT}. Along $U + t\Delta U$, each triangle's signed area is a quadratic $\det J_T(t) = a t^2 + b t + c$. We compute the smallest positive root $t_T^*$ solving $\det J_T(t) = \epsilon_A A_T(0)$ ($\epsilon_A = 10^{-5}$ in FP32) via Citardauq's formula. Over up to $8$ parallel passes, every vertex $i$ incident to an unsafe triangle ($t_T^* \le 1$) updates $\alpha_i \leftarrow \alpha_i \min_{T\ni i}(\gamma t_T^*)$ via \texttt{scatter\_reduce(amin)} ($\gamma = 0.85$), followed by a conservative global ray fallback if coupled corners remain. Rigid translations satisfy $a = b = 0$, leaving $\alpha_i \equiv 1$ everywhere.

\subsection{2D Planar-DAT: Boundary Collision Truncation}
To prevent non-adjacent boundary arcs from crossing without building a scaffold mesh~\cite{jiang2017simplicial} or stalling global line search~\cite{smith2015bijective}, we pair a $C^2$ cubic boundary repulsion potential ($r_c = 0.045$, $k_c = 150.0$, as in~\cite{li2020incremental}) with \textbf{2D Planar-DAT}. For each non-adjacent boundary vertex--edge pair $(v, e_{ab})$ within swept AABB radius $r_q = 1.2 r_c$, let $n$ be the closest-point unit normal from $e_{ab}$ to $v$ and $d$ the gap distance. Planar-DAT clamps only inward normal motion toward the separating half-plane ($v_n \ge -\tfrac{1}{2}\gamma d$, $a_n, b_n \le \tfrac{1}{2}\gamma d$, $\gamma=0.85$), leaving tangential motion along boundaries unconstrained. A final exact 2D CCD quadratic pass solves $(p(t)-a(t))\times(b(t)-a(t)) = 0$ over non-endpoint boundary pairs, clamping any remaining crossing time to $0.8 t_{\mathrm{toi}}$ and verifying zero discrete intersections at $U_{k+1}$.

\subsection{Unsupervised Pool Training}
NePO trains without ground-truth UV maps or teacher solvers. We maintain a $32$-mesh pool spanning $8$ procedural disk families (Gaussian peaks, deep domes, saddle waves, twisted ribbons, C-shapes, anisotropic grids, cone spikes, and steep tentacles) at resolutions $14\times 14$ to $38\times 38$ ($\le 2.7\text{K}$ faces, typical Tutte distortion $E_0 \in [3, 50]$). We hold out \emph{slit\_saddle}, \emph{spiral\_strip}, all scaling grids ($20\text{K}\text{--}250\text{K}$), all $245$ real meshes, and all non-SD energies (\texttt{arap}, \texttt{untangle}). Gradients flow through hard truncation via a straight-through estimator,
\[
  \Delta U_{\mathrm{safe}} = \mathrm{detach}(\Delta U_{\mathrm{act}}) + \mathrm{detach}(\alpha)\big(\Delta U_{\mathrm{prop}} - \mathrm{detach}(\Delta U_{\mathrm{prop}})\big).
\]
Using 2-step unrolled curriculum training ($0.3 E_1 + 0.7 E_2$ after $30\%$ progress), random $\SOtwo$ UV rotations, and unit-normalized per-trajectory gradients, training finishes in $4{,}000$ steps ($823\text{ s}$ on a single Apple M4 GPU).

\section{Experimental Evaluation}
\label{sec:experiments}

\begin{figure*}[t]
  \centering
  \includegraphics[width=0.95\textwidth]{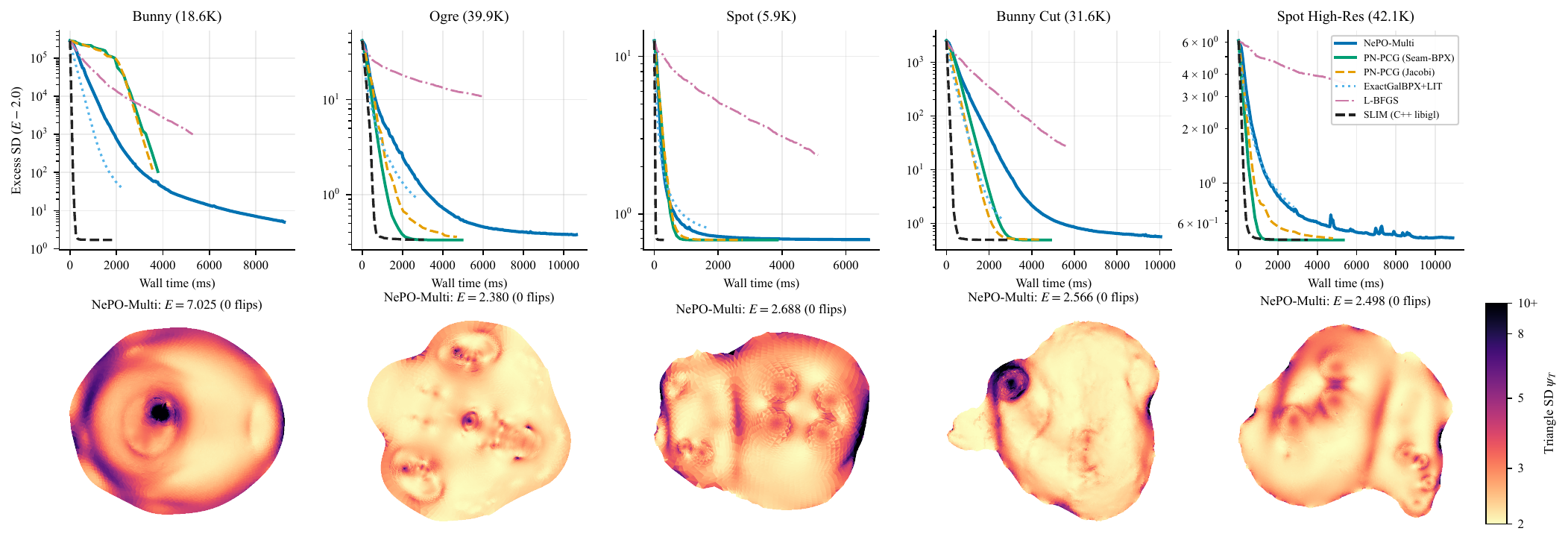}
  \caption{\textbf{Core Zero-Shot Real 3D Meshes (Canonical Run).} Top row: excess Symmetric Dirichlet $(E - 2.0)$ vs.\ wall time on five unseen real meshes, comparing \textbf{NePO-Multi}, GPU matrix-free \texttt{PN-PCG (Seam-BPX)} and \texttt{PN-PCG (Jacobi)}, \texttt{ExactGalBPX+LIT}, \texttt{L-BFGS}, and C++ \texttt{libigl} SLIM. Bottom row: NePO-Multi UV maps colored by triangle SD $\psi_T$, matching Table~\ref{tab:real_meshes} identically.}
  \Description{Five-column comparison of wall-clock convergence plots and color-mapped UV distortion embeddings produced by NePO-Multi across Bunny, Ogre, Spot, Bunny Cut, and Spot High-Res.}
  \label{fig:real_meshes}
\end{figure*}

\paragraph{Setup, Baselines, and Reproducibility.}
All GPU matrix-free solvers run in PyTorch $2.15$ (FP32) on an Apple M4 GPU (MPS backend, $16\text{ GB}$ unified memory). To evaluate both direct and matrix-free regimes thoroughly, we include three families of second-order baselines:
\begin{enumerate}
  \item \textbf{SLIM (C++ \texttt{libigl}):} native C++ \texttt{igl.slim\_precompute} / \texttt{slim\_solve} using Eigen \texttt{SimplicialLDLT} Cholesky with symbolic factorization reuse in FP64 (including precompute time in all totals).
  \item \textbf{SLIM (Accelerate METIS):} native C Apple Accelerate multithreaded supernodal Cholesky with \texttt{SparseOrderMetis} ordering and reusable symbolic factorization on the exact same SLIM system, representing the strongest CPU direct solver available on M4 (we report pure C symbolic+numeric solve time alongside full wall time).
  \item \textbf{GPU Matrix-Free \texttt{PN-PCG}:} Projected Newton on MPS using exact triangle-by-triangle SPD Hessian-vector products $v \mapsto H_{\mathrm{FEM}}^+ v$ ($25$ inner PCG steps, tolerance $10^{-3}$, CCD Armijo line search), tested with block-Jacobi (\texttt{Jacobi}), matrix-free Van\v{e}k smoothed aggregation (\texttt{SA-BPX}, $\tilde{P} = (I - \tfrac{1}{2} H_0^{-1} H) P$), and our Lemma~\ref{lem:seam_galerkin} preconditioner (\texttt{Seam-BPX}), plus a \texttt{PN-PCG (Seam-BPX)+LIT} ablation that replaces global line search with per-vertex Local-LIT.
\end{enumerate}
All learned models share matched parameter budgets: \texttt{NeDO2D} ($108.4\text{K}$), \texttt{NePO-Single} ($105.8\text{K}$), and \texttt{NePO-Multi} ($113.7\text{K}$). Analytical derivatives and coarse diagonal assembly were verified in double precision against finite differences and explicit matrix products (relative error $1.56\times 10^{-15}$). Because atomic GPU FP32 scatter reductions (\texttt{index\_add\_}) are non-deterministic across runs on singular trajectories, core tables and plots (Tables~\ref{tab:real_meshes}, \ref{tab:ablation} and Figures~\ref{fig:teaser}, \ref{fig:real_meshes}) report values from a single saved canonical run. Note also that flip-free validity ($0$ flips) is guaranteed by Local-LIT and the safeguard rather than by the learned network alone; learning governs convergence rate and numerical stability.

\begin{table*}[t]
  \centering
  \caption{Core zero-shot evaluation on $5$ unseen real 3D surfaces ($E_0$: Tutte energy; $E@100$: energy at $100$ steps; $E_{\mathrm{fin}}$: energy after $200$ single-pass steps, $30$ outer \texttt{PN-PCG} steps, or $30$ SLIM solves; T2T: wall time to reach $1.05\times E_{\mathrm{SLIM}}$; SG: safeguard triggers). \texttt{SLIM (Accel.\ METIS)} reports pure C symbolic+solve T2T (total time in text). Every run keeps $0$ flipped triangles.}
  \label{tab:real_meshes}
  \footnotesize
  \setlength{\tabcolsep}{2.4pt}
  \resizebox{\textwidth}{!}{%
  \begin{tabular}{@{}l rrr rr rr rr rr r r rr@{}}
    \toprule
    \textbf{Mesh ($V, F, E_0$)} & \multicolumn{3}{c}{\textbf{NePO-Multi (Ours)}} & \multicolumn{2}{c}{\textbf{PN-PCG (Seam-BPX)}} & \multicolumn{2}{c}{\textbf{PN-PCG (SA-BPX)}} & \multicolumn{2}{c}{\textbf{PN-PCG (Jacobi)}} & \textbf{PN+LIT} & \textbf{BPX+LIT} & \textbf{L-BFGS} & \multicolumn{2}{c}{\textbf{SLIM (libigl / Accel.\ C)}} \\
    \cmidrule(lr){2-4} \cmidrule(lr){5-6} \cmidrule(lr){7-8} \cmidrule(lr){9-10} \cmidrule(lr){14-15}
     & $E@100$ & $E_{\mathrm{fin}}$ & T2T (ms) / SG & $E_{\mathrm{fin}}$ & T2T (ms) & $E_{\mathrm{fin}}$ & T2T (ms) & $E_{\mathrm{fin}}$ & T2T (ms) & $E_{\mathrm{fin}}$ & $E_{\mathrm{fin}}$ & $E_{\mathrm{fin}}$ & $E_{\mathrm{fin}}$ & T2T (ms) \\
    \midrule
    \textbf{Bunny} ($9.4\text{K}, 18.6\text{K}, 2.87\!\times\!10^5$) & \textbf{34.86} & \textbf{7.025} & --- / 97 & 107.90 & --- & 79{,}399 & --- & 121.52 & --- & 306{,}139 & 37.69 & 1003.4 & \textbf{3.705} & 316 / \textbf{61} \\
    \textbf{Ogre} ($20.0\text{K}, 39.9\text{K}, 43.73$) & 2.498 & 2.380 & 6162 / 5 & \textbf{2.335} & \textbf{1803} & \textbf{2.334} & 3318 & 2.360 & 3004 & 42.90 & 2.892 & 12.881 & 2.336 & 704 / \textbf{114} \\
    \textbf{Spot} ($3.0\text{K}, 5.9\text{K}, 14.55$) & 2.699 & 2.688 & 1026 / 0 & \textbf{2.685} & \textbf{600} & \textbf{2.685} & 1582 & \textbf{2.685} & 699 & 3.760 & 2.808 & 4.367 & \textbf{2.685} & 45 / \textbf{13} \\
    \textbf{Bunny Cut} ($15.9\text{K}, 31.6\text{K}, 2520$) & 3.131 & 2.566 & 8787 / 0 & \textbf{2.493} & 2916 & \textbf{2.493} & 9193 & 2.502 & \textbf{2599} & 3102.9 & 3.156 & 29.063 & 2.494 & 608 / \textbf{100} \\
    \textbf{Spot High-Res} ($21.2\text{K}, 42.1\text{K}, 8.12$) & 2.545 & 2.498 & 4006 / 1 & \textbf{2.485} & \textbf{994} & \textbf{2.485} & 1881 & 2.495 & 1770 & 2.490 & 2.738 & 5.501 & 2.486 & 391 / \textbf{108} \\
    \bottomrule
  \end{tabular}}
\end{table*}

\subsection{Core Real 3D Meshes: Direct, Krylov, and Learned Solvers}
\label{sec:exp_real}
Table~\ref{tab:real_meshes} and Figure~\ref{fig:real_meshes} separate the behavior of direct solvers, matrix-free Krylov preconditioners, and single-pass learned updates across the five unseen core surfaces ($5.9\text{K}\text{--}42.1\text{K}$ faces):
\begin{itemize}
  \item \textbf{CPU direct solvers on $6\text{K}\text{--}42\text{K}$ disks:} Native sparse Cholesky remains the fastest solver in wall-clock T2T at these moderate 2D sizes: \texttt{libigl SimplicialLDLT} finishes in $45\text{--}704\text{ ms}$, and multithreaded supernodal \texttt{Accelerate METIS} finishes in $13\text{--}114\text{ ms}$ pure C ($28\text{--}218\text{ ms}$ total).
  \item \textbf{Seam-BPX vs.\ SA-BPX and Jacobi inside GPU \texttt{PN-PCG}:} On all five core meshes, \texttt{Seam-BPX} outperforms matrix-free Van\v{e}k smoothed aggregation (\texttt{SA-BPX}): $1.7\times\text{--}3.2\times$ faster T2T on the four smoother surfaces (because smoothing adds two extra Hessian--vector products per PCG step, nearly doubling per-iteration cost: $16.4$ vs.\ $8.1\text{ ms/cg}$ on \emph{Ogre}), and dramatically better on singular \emph{Bunny} ($E = 107.9$ vs.\ $79{,}399$; single-system PCG residual at $k=25$ is $1.19\times 10^{-2}$ for \texttt{Seam-BPX} vs.\ $8.10\times 10^{-2}$ for \texttt{SA-BPX}), confirming Section~\ref{sec:method}'s observation that smoothed prolongation shears collapsed tips. Relative to \texttt{Jacobi}, \texttt{Seam-BPX} speeds up \emph{Ogre} ($1.67\times$) and \emph{Spot High-Res} ($1.78\times$), while trailing slightly on \emph{Bunny Cut} ($2.92\text{ s}$ vs.\ $2.60\text{ s}$).
  \item \textbf{Localized extreme singularity and the \texttt{PN-PCG+LIT} ablation (\emph{Bunny} $18.6\text{K}$, $E_0 = 2.87\times 10^5$):} Global CCD line search inside \texttt{PN-PCG} stalls at $107.9$ (\texttt{Seam-BPX}) and $121.5$ (\texttt{Jacobi}) because the collapsed ear tip caps the global step size. Crucially, simply replacing global line search inside \texttt{PN-PCG} with Local-LIT (\texttt{PN+LIT}) \emph{degrades} convergence severely ($E = 306{,}139$ on \emph{Bunny}, $42.90$ on \emph{Ogre}, $3{,}103$ on \emph{Bunny Cut}): a coupled Newton step $d = -H_{\mathrm{FEM}}^{-1} g$ moves adjacent singular vertices in lockstep ($d_i \approx d_j$), so non-uniform per-vertex clipping ($\alpha_i \neq \alpha_j$) breaks this rigid cancellation and increases energy. By contrast, \textbf{NePO-Multi} outputs diagonally preconditioned, radially capped steps trained end-to-end through straight-through Local-LIT, reaching $E = 7.025$---$15\times$ lower than line-searched \texttt{PN-PCG (Seam-BPX)}, $5.4\times$ lower than unlearned \texttt{ExactGalBPX+LIT} ($37.69$), $9.9\times$ lower than \texttt{NePO-Single} ($69.90$), $6.3\times$ lower than \texttt{NeDO2D} ($44.19$), and $143\times$ lower than \texttt{L-BFGS} ($1003.4$).
\end{itemize}

\begin{figure*}[t]
  \centering
  \includegraphics[width=0.98\textwidth]{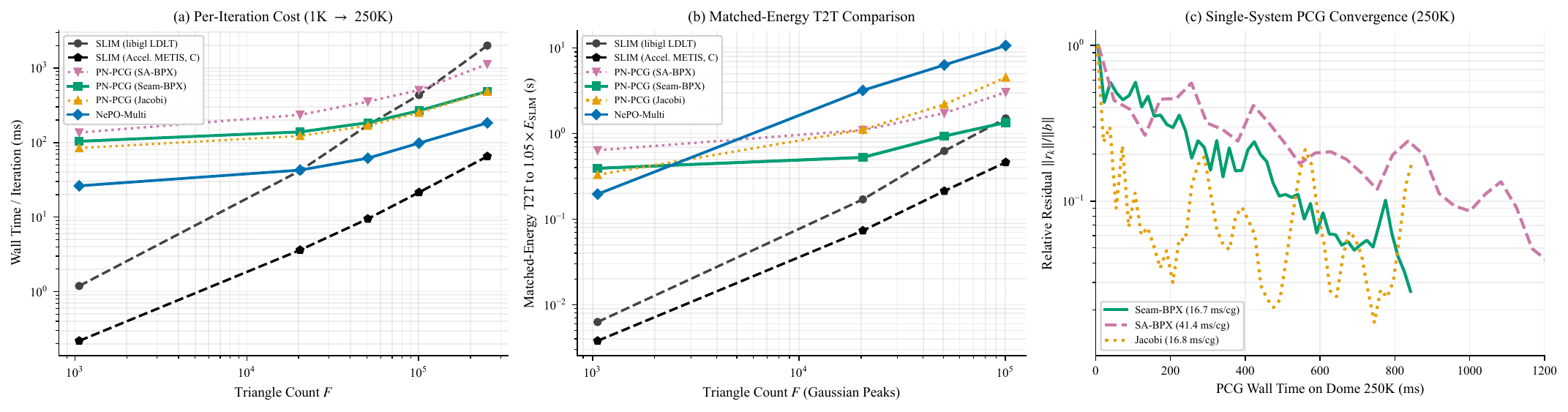}
  \caption{\textbf{Controlled Resolution Scaling ($1\text{K} \to 250\text{K}$ Faces) and Krylov PCG Convergence.} \textbf{(a)} Per-iteration wall time: non-supernodal \texttt{libigl LDLT} grows superlinearly ($1.2 \to 1996\text{ ms/iter}$), while multithreaded supernodal \texttt{Accelerate METIS} stays fastest ($0.2 \to 65.1\text{ ms/iter}$); matrix-free GPU \texttt{Seam-BPX} ($104 \to 486\text{ ms/iter}$) and \textbf{NePO-Multi} ($26 \to 183\text{ ms/iter}$) grow gently with $O(F)$ memory. \textbf{(b)} Matched-energy T2T ($1.05\times E_{\mathrm{SLIM}}$) on \emph{Gaussian Peaks}: \texttt{PN-PCG (Seam-BPX)} beats both \texttt{Jacobi} ($3.4\times$ at $100\text{K}$) and \texttt{SA-BPX} ($1.6\times$) and crosses non-supernodal \texttt{libigl LDLT} at $100\text{K}$ ($1.35\text{ s}$ vs.\ $1.51\text{ s}$), while supernodal \texttt{Accelerate METIS} remains fastest ($0.46\text{ s}$ pure C). \textbf{(c)} Single-system Krylov PCG residual $\|r_k\|/\|b\|$ vs.\ wall time on \emph{Dome} $250\text{K}$: \texttt{Seam-BPX} ($16.7\text{ ms/cg}$) reaches $2.6\times 10^{-2}$ in $835\text{ ms}$, versus $1.8\times 10^{-1}$ for \texttt{Jacobi} ($7\times$ higher) and $2.4\times 10^{-1}$ for \texttt{SA-BPX} ($41.4\text{ ms/cg}$).}
  \Description{Three-panel scaling figure comparing per-iteration wall time, matched-energy T2T across direct and GPU solvers, and single-system PCG residual decay on Dome 250K.}
  \label{fig:scaling}
\end{figure*}

\begin{table}[t]
  \centering
  \caption{Controlled scaling ($1\text{K}\to 250\text{K}$ faces) on \emph{Gaussian Peaks} and \emph{Deep Dome} reporting per-iteration cost, matched-energy T2T ($1.05\times E_{\mathrm{SLIM}}$), and mean inner PCG residual $r_{\mathrm{cg}}$ (pure C solve time shown for \texttt{Accelerate METIS}; total time in text). Bold marks fastest overall and fastest matrix-free GPU T2T.}
  \label{tab:scaling}
  \footnotesize
  \setlength{\tabcolsep}{2.4pt}
  \resizebox{\columnwidth}{!}{%
  \begin{tabular}{@{}l l rrrrr@{}}
    \toprule
    \textbf{Mesh ($F$)} & \textbf{Method} & \textbf{$E_{\mathrm{fin}}$} & \textbf{ms / it} & \textbf{Iters} & \textbf{$r_{\mathrm{cg}}$} & \textbf{T2T (s)} \\
    \midrule
    \multirow{6}{*}{\shortstack[l]{Peaks 1K\\($1{,}058$)}}
      & SLIM (Accel.\ METIS, C) & 2.943 & 0.2 & 3 & --- & \textbf{0.004} \\
      & SLIM (libigl LDLT) & 2.945 & 1.2 & 3 & --- & 0.006 \\
      & PN-PCG (Seam-BPX) & 2.943 & 103.8 & 4 & 0.021 & 0.393 \\
      & PN-PCG (SA-BPX) & 2.943 & 143.6 & 4 & 0.010 & 0.639 \\
      & PN-PCG (Jacobi) & 2.943 & 84.3 & 4 & 0.026 & 0.330 \\
      & NePO-Multi & 2.943 & 26.2 & 7 & --- & \textbf{0.196} \\
    \midrule
    \multirow{6}{*}{\shortstack[l]{Peaks 20K\\($20{,}402$)}}
      & SLIM (Accel.\ METIS, C) & 2.931 & 3.6 & 3 & --- & \textbf{0.073} \\
      & SLIM (libigl LDLT) & 2.932 & 41.8 & 3 & --- & 0.170 \\
      & \textbf{PN-PCG (Seam-BPX)} & 2.931 & 138.7 & 4 & 0.107 & \textbf{0.527} \\
      & PN-PCG (SA-BPX) & 2.931 & 243.4 & 4 & 0.042 & 1.101 \\
      & PN-PCG (Jacobi) & 2.936 & 122.5 & 9 & 0.294 & 1.112 \\
      & NePO-Multi & 2.996 & 42.7 & 74 & --- & 3.199 \\
    \midrule
    \multirow{6}{*}{\shortstack[l]{Peaks 50K\\($50{,}562$)}}
      & SLIM (Accel.\ METIS, C) & 2.930 & 9.5 & 3 & --- & \textbf{0.213} \\
      & SLIM (libigl LDLT) & 2.931 & 170.5 & 3 & --- & 0.626 \\
      & \textbf{PN-PCG (Seam-BPX)} & 2.930 & 184.3 & 5 & 0.305 & \textbf{0.935} \\
      & PN-PCG (SA-BPX) & 2.930 & 355.1 & 5 & 0.212 & 1.733 \\
      & PN-PCG (Jacobi) & 2.986 & 168.2 & 13 & 0.514 & 2.191 \\
      & NePO-Multi & 3.028 & 61.6 & 102 & --- & 6.334 \\
    \midrule
    \multirow{6}{*}{\shortstack[l]{Peaks 100K\\($100{,}352$)}}
      & SLIM (Accel.\ METIS, C) & 2.930 & 21.4 & 3 & --- & \textbf{0.462} \\
      & SLIM (libigl LDLT) & 2.931 & 433.4 & 3 & --- & 1.505 \\
      & \textbf{PN-PCG (Seam-BPX)} & 2.930 & 266.7 & 5 & 0.610 & \textbf{1.350} \\
      & PN-PCG (SA-BPX) & 2.930 & 508.2 & 6 & 0.443 & 3.049 \\
      & PN-PCG (Jacobi) & 3.049 & 251.3 & 18 & 0.728 & 4.534 \\
      & NePO-Multi & 2.971 & 98.2 & 108 & --- & 10.693 \\
    \midrule
    \multirow{6}{*}{\shortstack[l]{Dome 250K\\($250{,}632$)}}
      & SLIM (Accel.\ METIS, C) & 2.035 & 65.1 & 1 & --- & \textbf{0.798} \\
      & SLIM (libigl LDLT) & 2.035 & 1995.6 & 1 & --- & 2.712 \\
      & \textbf{PN-PCG (Seam-BPX)} & 2.035 & 486.2 & 6 & 0.488 & \textbf{2.917} \\
      & PN-PCG (SA-BPX) & 2.035 & 1120.4 & 5 & 0.631 & 5.602 \\
      & PN-PCG (Jacobi) & 2.206 & 483.0 & --- & 0.892 & --- \\
      & NePO-Multi & 2.054 & 183.3 & 106 & --- & 20.167 \\
    \bottomrule
  \end{tabular}}
\end{table}

\subsection{Resolution Scaling ($1\text{K}\to 250\text{K}$) and Krylov PCG Quality}
\label{sec:exp_scaling}
Table~\ref{tab:scaling} and Figure~\ref{fig:scaling} compare per-iteration cost, matched-energy T2T ($1.05\times E_{\mathrm{SLIM}}$), and inner PCG convergence from $1\text{K}$ to $250.6\text{K}$ triangles. Three clear trends emerge:
\begin{enumerate}
  \item \textbf{Matrix-free GPU preconditioners:} Inside \texttt{PN-PCG}, \texttt{Seam-BPX} dominates both \texttt{Jacobi} and matrix-free Van\v{e}k \texttt{SA-BPX} across every resolution $\ge 20\text{K}$. Outer Newton iterations remain nearly flat ($4\to 4\to 5\to 5$ on \emph{Peaks} $1\text{K}\text{--}100\text{K}$ and $6$ on \emph{Dome} $250\text{K}$), whereas \texttt{Jacobi} climbs to $18$ iterations at $100\text{K}$ ($3.4\times$ slower) and fails to reach $1.05\times$ on \emph{Dome} $250\text{K}$. On the exact same $250\text{K}$ linear system (Figure~\ref{fig:scaling}(c)), $50$ inner CG steps ($835\text{ ms}$) drive the relative residual $\|r_k\|/\|b\|$ to $2.63\times 10^{-2}$ with \texttt{Seam-BPX} ($16.7\text{ ms/cg}$), compared to $1.80\times 10^{-1}$ with \texttt{Jacobi} ($7\times$ higher) and $2.4\times 10^{-1}$ at the same wall time with \texttt{SA-BPX} ($41.4\text{ ms/cg}$ due to extra smoothing matvecs). Note that while outer iterations stay flat, the $25$-step inner residual $r_{\mathrm{cg}}$ still grows with mesh size ($0.021\to 0.610$), reflecting the diagonal-only coarse solve.
  \item \textbf{Supernodal vs.\ simplicial direct Cholesky:} Non-supernodal \texttt{libigl SimplicialLDLT} scales steeply ($1.2\to 1995.6\text{ ms/iter}$), allowing \texttt{PN-PCG (Seam-BPX)} to overtake it on \emph{Peaks} $100\text{K}$ ($1.35\text{ s}$ vs.\ $1.51\text{ s}$). However, multithreaded supernodal \texttt{Accelerate} METIS cuts direct factorization cost dramatically ($21.4\text{ ms/iter}$ at $100\text{K}$, $65.1\text{ ms/iter}$ at $250\text{K}$; T2T $0.46\text{ s}$ pure C / $0.81\text{ s}$ total at $100\text{K}$, $0.80\text{ s}$ pure C / $1.08\text{ s}$ total at $250\text{K}$), remaining faster than eager-PyTorch GPU solvers across all tested 2D resolutions.
  \item \textbf{Single-pass \texttt{NePO-Multi}:} Per-iteration cost is $2.7\times$ cheaper than \texttt{PN-PCG (Seam-BPX)} at $250\text{K}$ ($183\text{ ms}$ vs.\ $486\text{ ms}$), but its iteration count to $1.05\times$ grows with mesh diameter ($7\to 108$), making it slower end-to-end than \texttt{PN-PCG (Seam-BPX)} on smooth grids while still outperforming \texttt{L-BFGS} (which fails to reach the target on all meshes $\ge 20\text{K}$).
\end{enumerate}

\begin{figure*}[t]
  \centering
  \includegraphics[width=\textwidth]{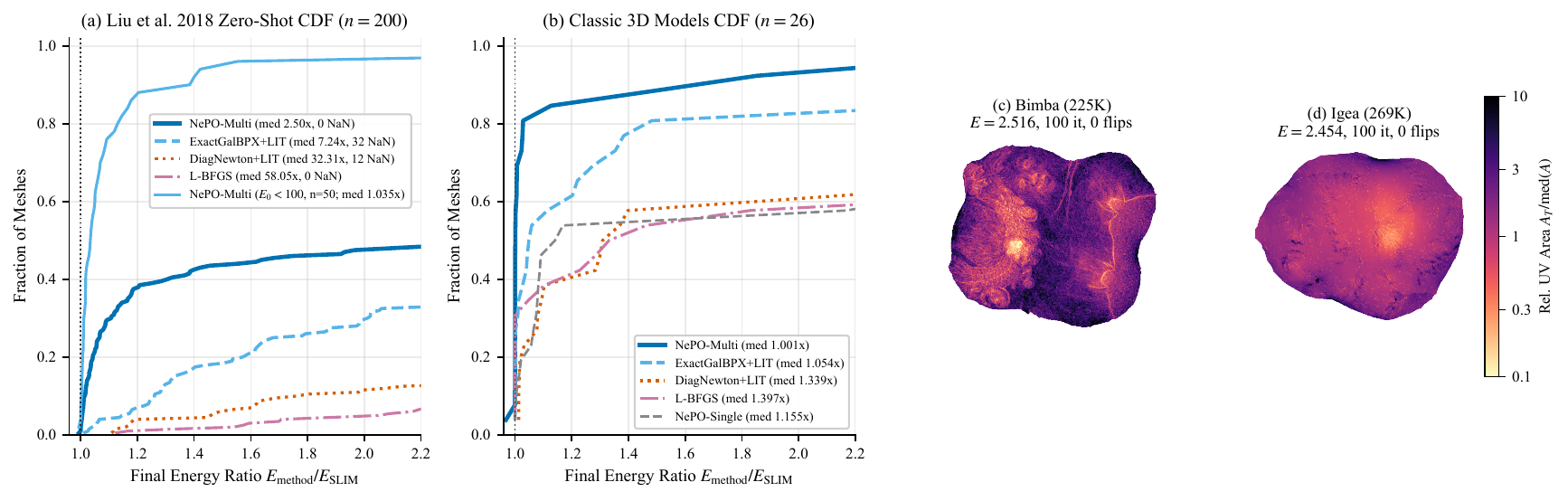}
  \caption{\textbf{Large-Scale External Zero-Shot Evaluation ($236$ Free-Boundary 3D Meshes).} \textbf{(a)} Dolan--Mor\'{e} performance profile~\cite{dolan2002benchmarking} on $200$ unique surfaces from \citet{liu2018progressive} (NaN failures counted as $+\infty$): \textbf{NePO-Multi} attains $0$ NaNs and $0$ flips (median $2.50\times$ SLIM overall, $1.035\times$ on the $50$ moderate-$E_0$ meshes), whereas unlearned \texttt{ExactGalBPX+LIT} and \texttt{DiagNewton+LIT} produce NaNs on $32$ and $12$ meshes, respectively. \textbf{(b)} Zero-shot quality CDF on $26$ classic SIGGRAPH 3D models (median $1.001\times$ SLIM, $80.8\%$ within $1.05\times$). \textbf{(c--d)} Zero-shot UV maps produced by NePO-Multi on quarter-million-triangle scans \emph{Bimba} ($224.9\text{K}$) and \emph{Igea} ($268.7\text{K}$) with $0$ flipped triangles (colored by relative UV triangle area).}
  \Description{Four-panel external benchmark figure showing the 200-mesh Liu et al. 2018 CDF, 26-mesh classic 3D models CDF, and zero-shot UV maps of Bimba 225K and Igea 269K.}
  \label{fig:external}
\end{figure*}

\begin{table*}[t]
  \centering
  \caption{External zero-shot evaluation across $236$ unseen free-boundary real 3D meshes ($26$ classic models from \texttt{common-3d-test-models} + \texttt{libigl}, $10$ large scans $49\text{K}\text{--}269\text{K}$, and $200$ unique surfaces from \citet{liu2018progressive}; no retraining). Median $E/E_{\mathrm{SLIM}}$ counts NaNs as $+\infty$ to avoid survivor bias. Note: SLIM reference energies here use $15\text{--}35$ FP64 sparse solves (verified within $0.002$ of C++ \texttt{libigl} SLIM on all $5$ core meshes); see Table~\ref{tab:scaling} for direct wall-clock T2T.}
  \label{tab:external_summary}
  \footnotesize
  \setlength{\tabcolsep}{3.8pt}
  \resizebox{\textwidth}{!}{%
  \begin{tabular}{@{}l l r r r r r r r@{}}
    \toprule
    \textbf{External Subset} & \textbf{Method} & \textbf{Finite} & \textbf{0-Flip} & \textbf{Med $E$ (fin)} & \textbf{Med $E/E_{\mathrm{SLIM}}$} & \textbf{$\le 1.05\times$ SLIM} & \textbf{$\le 1.20\times$ SLIM} & \textbf{NePO Win Rate} \\
    \midrule
    \multirow{5}{*}{\shortstack[l]{\textbf{Classic 3D Models} ($n=26$)\\$436\text{--}51.7\text{K}$ faces (med $6.7\text{K}$)}}
      & \textbf{NePO-Multi} & \textbf{100.0\%} & 100.0\% & \textbf{2.381} & \textbf{1.001} & \textbf{80.8\%} & \textbf{84.6\%} & --- \\
      & ExactGalBPX+LIT & 100.0\% & 100.0\% & 2.556 & 1.054 & 50.0\% & 65.4\% & 100.0\% \\
      & DiagNewton+LIT & 100.0\% & 100.0\% & 3.354 & 1.339 & 23.1\% & 42.3\% & 96.2\% \\
      & L-BFGS & 100.0\% & 100.0\% & 3.417 & 1.397 & 34.6\% & 42.3\% & 84.6\% \\
      & SLIM (ref., 35 it) & 100.0\% & 100.0\% & 2.372 & 1.000 & 100.0\% & 100.0\% & 15.4\% \\
    \midrule
    \multirow{5}{*}{\shortstack[l]{\textbf{Liu et al.\ 2018 All} ($n=200$)\\$1.8\text{K}\text{--}48.7\text{K}$ faces (med $14.3\text{K}$)}}
      & \textbf{NePO-Multi} & \textbf{100.0\%} & 100.0\% & \textbf{8.622} & \textbf{2.502} & \textbf{21.0\%} & \textbf{37.5\%} & --- \\
      & ExactGalBPX+LIT & 84.0\% & 100.0\% & 13.545 & 7.240 & 2.0\% & 7.0\% & 79.0\% \\
      & DiagNewton+LIT & 94.0\% & 100.0\% & 78.976 & 32.310 & 0.0\% & 4.0\% & 81.0\% \\
      & L-BFGS & 100.0\% & 100.0\% & 203.390 & 58.054 & 0.0\% & 1.0\% & 83.0\% \\
      & SLIM (ref., 35 it) & 100.0\% & 100.0\% & 3.624 & 1.000 & 100.0\% & 100.0\% & 1.0\% \\
    \midrule
    \multirow{2}{*}{\emph{Liu Moderate} ($E_0 < 100$, $n=50$)}
      & \textbf{NePO-Multi} & \textbf{100.0\%} & 100.0\% & \textbf{2.769} & \textbf{1.035} & \textbf{58.0\%} & \textbf{86.0\%} & --- \\
      & ExactGalBPX / L-BFGS & 98\% / 100\% & 100\% & 3.631 / 8.891 & 1.293 / 3.327 & 8.0\% / 0.0\% & 28.0\% / 4.0\% & --- \\
    \multirow{2}{*}{\emph{Liu High} ($100 \le E_0 < 10^4$, $n=88$)}
      & \textbf{NePO-Multi} & \textbf{100.0\%} & 100.0\% & \textbf{7.764} & \textbf{2.245} & \textbf{14.8\%} & \textbf{34.1\%} & --- \\
      & ExactGalBPX / L-BFGS & 99\% / 100\% & 100\% & 18.68 / 143.8 & 5.347 / 39.16 & 0.0\% / 0.0\% & 0.0\% / 0.0\% & --- \\
    \multirow{2}{*}{\emph{Liu Extreme} ($E_0 \ge 10^4$, $n=62$)}
      & \textbf{NePO-Multi} & \textbf{100.0\%} & 100.0\% & 95{,}047 & 18{,}071 & 0.0\% & 3.2\% & --- \\
      & ExactGalBPX / DiagN & 51.6\% / 80.6\% & 100\% & 413.9 / 7454 & $\infty$ / 4476 & 0.0\% / 0.0\% & 0.0\% / 0.0\% & --- \\
    \midrule
    \textbf{Large Real Scans (Fixed Budget)} & \textbf{Faces ($E_0$)} & \multicolumn{2}{c}{\textbf{NePO-Multi $E$ (Iters, Time)}} & \textbf{BPX+LIT $E$} & \textbf{DiagN $E$} & \textbf{L-BFGS $E$} & \textbf{SLIM Ref.\ $E$} & \textbf{NePO Flips/SG} \\
    \midrule
    \emph{David} (\texttt{LIM}) & $48{,}652$ ($28.31$) & \multicolumn{2}{c}{\textbf{3.548} (150 it, 5.68 s)} & 9.907 & 14.538 & 18.306 & 3.211 & 0 / 72 \\
    \emph{Nefertiti} (\texttt{c3d}) & $99{,}938$ ($5.59$) & \multicolumn{2}{c}{\textbf{2.572} (100 it, 5.67 s)} & 3.202 & 3.684 & 4.858 & 2.293 & 0 / 15 \\
    \emph{Bimba} (\texttt{c3d}) & $224{,}906$ ($5.96$) & \multicolumn{2}{c}{\textbf{2.516} (100 it, 10.66 s)} & 3.108 & 3.749 & 5.379 & 2.322 & 0 / 10 \\
    \emph{Igea} (\texttt{c3d}) & $268{,}686$ ($3.88$) & \multicolumn{2}{c}{\textbf{2.454} (100 it, 12.02 s)} & 2.861 & 3.156 & 3.615 & 2.313 & 0 / 1 \\
    \bottomrule
  \end{tabular}}
\end{table*}

\subsection{Large-Scale External Zero-Shot Benchmarks}
\label{sec:exp_external}
To evaluate zero-shot generalization without manual curation, we ran our fixed checkpoint across $240$ unseen external meshes from \texttt{common-3d-test-models}, \texttt{libigl-tutorial-data}, and the LIM benchmark~\cite{du2020lifting}: $236$ free-boundary 3D surfaces ($26$ classic models, $10$ large scans up to $268.7\text{K}$ faces, and $200$ uniformly strided unique disks from \citet{liu2018progressive}) plus $4$ fixed-boundary untangling disks (reported in Section~\ref{sec:exp_zeroshot}), for $245$ unseen real meshes total including Table~\ref{tab:real_meshes}.

\paragraph{Classic 3D Models ($n = 26$, $436\text{--}51.7\text{K}$ faces).}
In Figure~\ref{fig:external}(b) and Table~\ref{tab:external_summary}, \textbf{NePO-Multi} attains a median ratio of $1.001\times$ SLIM ($80.8\%$ within $1.05\times$), outperforming \texttt{ExactGalBPX+LIT} on $26/26$ meshes ($100\%$), \texttt{DiagNewton+LIT} on $25/26$ ($96.2\%$), \texttt{NePO-Single} on $23/26$ ($88.5\%$), and \texttt{L-BFGS} on $22/26$ ($84.6\%$). On severely distorted \emph{Cow} ($E_0 = 62{,}579$), \texttt{ExactGalBPX+LIT} diverges to $3.74\times 10^8$, while NePO-Multi reaches $3.992$.

\paragraph{Unbiased 200-Mesh Benchmark from \citet{liu2018progressive}.}
Across $200$ unique disks ($1.8\text{K}\text{--}48.7\text{K}$ faces, $150$ matrix-free steps), \texttt{NePO-Multi} completes all $200/200$ meshes finitely without inversions, whereas unlearned \texttt{ExactGalBPX+LIT} suffers $32/200$ ($16.0\%$) NaN failures and \texttt{DiagNewton+LIT} suffers $12/200$ ($6.0\%$). Overall, NePO-Multi reaches a median ratio of $2.50\times$ SLIM (with $21.0\%$ within $1.05\times$), strictly outperforming \texttt{ExactGalBPX+LIT} ($7.24\times$, $79\%$ win rate), \texttt{DiagNewton+LIT} ($32.3\times$, $81\%$), and \texttt{L-BFGS} ($58.1\times$, $83\%$).

Stratifying by initial Tutte distortion $E_0$ isolates where single-pass FP32 neural optimization works well and where it breaks down (Table~\ref{tab:external_summary}):
\begin{itemize}
  \item \emph{Moderate ($E_0 < 100$, $n = 50$, near training range):} median $1.035\times$ SLIM, $58.0\%$ within $1.05\times$, $86.0\%$ within $1.20\times$ (vs.\ $28.0\%$ for \texttt{BPX} and $4.0\%$ for \texttt{L-BFGS}).
  \item \emph{High ($100 \le E_0 < 10^4$, $n = 88$):} median $2.245\times$ SLIM, $34.1\%$ within $1.20\times$ (other matrix-free baselines score $0.0\%$).
  \item \emph{Extreme ($E_0 \ge 10^4$, $n = 62$):} \texttt{ExactGalBPX+LIT} crashes on $30/62$ ($48.4\%$) meshes. While \texttt{NePO-Multi} stays finite on all $62/62$ meshes, its median final ratio ($18{,}071\times$) remains far behind FP64 SLIM (median $E = 5.29$) within $150$ FP32 steps.
\end{itemize}

\paragraph{Large Real Scans ($49\text{K}\text{--}268.7\text{K}$ faces).}
At fixed $100\text{--}150$ iteration budgets on \emph{David} ($48.7\text{K}$), \emph{Nefertiti} ($99.9\text{K}$), \emph{Bimba} ($224.9\text{K}$), and \emph{Igea} ($268.7\text{K}$), NePO-Multi beats \texttt{ExactGalBPX+LIT}, \texttt{DiagNewton+LIT}, and \texttt{L-BFGS} on all four scans with $0$ flips (Figure~\ref{fig:external}(c--d)). Note that at $100$ iterations its excess distortion $(E - 2)$ on \emph{Bimba} ($0.516$ vs.\ $0.322$) and \emph{Igea} ($0.454$ vs.\ $0.313$) remains higher than converged SLIM; we therefore report fixed-budget quality here and refer to Table~\ref{tab:scaling} for matched-energy T2T against C++ \texttt{libigl} SLIM. On extreme long-limbed scans (\emph{Armadillo}, \emph{Lucy}, $E_0 > 5\times 10^5$), \texttt{DiagNewton+LIT} and \texttt{ExactGalBPX+LIT} hit NaN while NePO-Multi remains finite ($0$ flips) but far from SLIM's optimum.

\begin{figure}[t]
  \centering
  \includegraphics[width=\columnwidth]{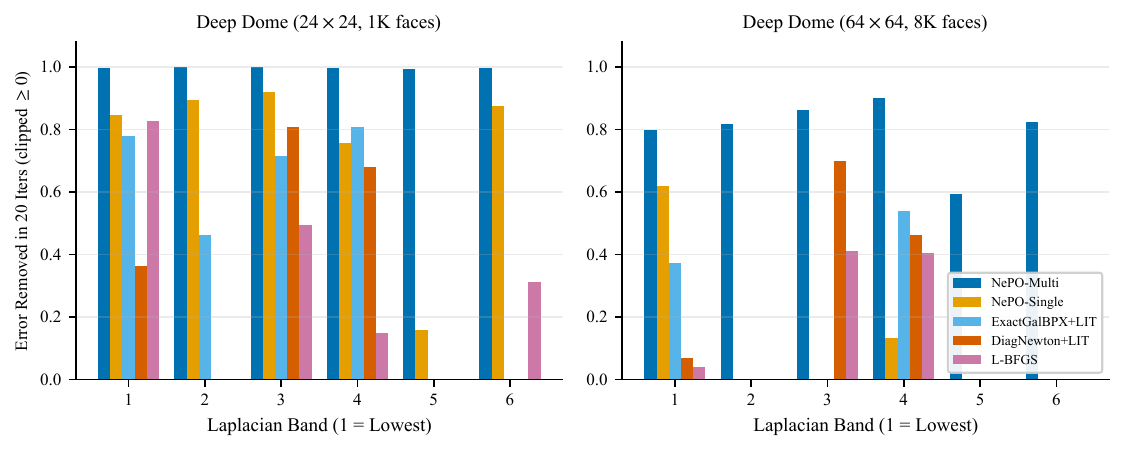}
  \caption{\textbf{6-Band Spectral Convergence at $24\times 24$ ($1\text{K}$) and $64\times 64$ ($8\text{K}$).} Fraction of Procrustes-aligned error removed in $20$ iterations on \emph{Deep Dome}. NePO-Multi maintains $59\%\text{--}90\%$ removal across all six bands even at $64\times 64$, where single-scale and unlearned baselines stall or oscillate.}
  \Description{Bar charts comparing 6-band graph Laplacian spectral error removal in 20 iterations at 24x24 and 64x64 resolutions on Deep Dome.}
  \label{fig:spectral}
\end{figure}

\begin{table}[t]
  \centering
  \caption{Fraction of spectral error removed in $20$ iterations across $6$ graph Laplacian bands (B1 = lowest) at both $24\times 24$ ($1\text{K}$) and $64\times 64$ ($8\text{K}$ faces).}
  \label{tab:spectral}
  \footnotesize
  \setlength{\tabcolsep}{2.6pt}
  \resizebox{\columnwidth}{!}{%
  \begin{tabular}{@{}ll rrrrrr@{}}
    \toprule
    \textbf{Mesh (Res.)} & \textbf{Method} & \textbf{B1} & \textbf{B2} & \textbf{B3} & \textbf{B4} & \textbf{B5} & \textbf{B6} \\
    \midrule
    \multirow{3}{*}{Dome $24^2$} & \textbf{NePO-Multi} & \textbf{0.998} & \textbf{0.999} & \textbf{0.999} & \textbf{0.998} & \textbf{0.993} & \textbf{0.997} \\
     & ExactGalBPX & 0.780 & 0.461 & 0.717 & 0.808 & -0.064 & -0.151 \\
     & L-BFGS & 0.827 & -0.102 & 0.496 & 0.149 & -1.689 & 0.312 \\
    \midrule
    \multirow{3}{*}{Peaks $24^2$} & \textbf{NePO-Multi} & \textbf{0.964} & \textbf{0.977} & \textbf{0.950} & \textbf{0.949} & \textbf{0.920} & \textbf{0.923} \\
     & ExactGalBPX & 0.370 & 0.863 & 0.731 & 0.758 & 0.701 & 0.575 \\
     & L-BFGS & 0.087 & 0.745 & 0.038 & 0.388 & 0.537 & 0.140 \\
    \midrule
    \multirow{4}{*}{Dome $64^2$} & \textbf{NePO-Multi} & \textbf{0.799} & \textbf{0.819} & \textbf{0.864} & \textbf{0.899} & \textbf{0.592} & \textbf{0.825} \\
     & NePO-Single & 0.619 & -1.157 & -1.598 & 0.132 & -2.358 & -0.698 \\
     & ExactGalBPX & 0.372 & -1.978 & -0.431 & 0.538 & -5.298 & -1.745 \\
     & L-BFGS & 0.038 & -1.246 & 0.410 & 0.403 & -2.449 & -1.983 \\
    \midrule
    \multirow{3}{*}{Peaks $64^2$} & \textbf{NePO-Multi} & \textbf{0.430} & -0.760 & -7.683 & \textbf{0.573} & -3.289 & -1.845 \\
     & ExactGalBPX & 0.127 & -2.032 & -31.47 & 0.461 & -4.046 & -8.538 \\
     & L-BFGS & 0.004 & -0.046 & -1.013 & 0.080 & -0.315 & -0.031 \\
    \bottomrule
  \end{tabular}}
\end{table}

\subsection{Spectral Error Reduction Across Resolutions}
\label{sec:exp_spectral}
We project the Procrustes-aligned error $U_{\mathrm{align}}^{(20)} - U^*$ onto six uniform spectral bands of the combinatorial graph Laplacian at both $24\times 24$ ($1\text{K}$ faces) and $64\times 64$ ($8\text{K}$ faces) in Table~\ref{tab:spectral} and Figure~\ref{fig:spectral}. At $24\times 24$, NePO-Multi removes $99.3\%\text{--}99.9\%$ across all six bands on \emph{Deep Dome} and $92.0\%\text{--}97.7\%$ on \emph{Gaussian Peaks}. Scaling up $8\times$ to $64\times 64$ exposes both the strength and the limitation of single-pass diagonal BPX: on \emph{Deep Dome}, NePO-Multi still removes $79.9\%$ of Band~1 and $59.2\%\text{--}89.9\%$ across all bands (versus $37.2\%$ Band~1 for \texttt{ExactGalBPX} and $3.8\%$ for \texttt{L-BFGS}). On multi-peak \emph{Gaussian Peaks} $64\times 64$, however, piecewise-constant cluster prolongation injects transient jump discontinuities along cluster boundaries: at step $20$, mid- and high-frequency modes are \emph{amplified} ($-7.68$ on B3 and $-3.29$ on B5 for \texttt{NePO-Multi}, and $-31.47$ on B3 for unlearned \texttt{ExactGalBPX}) before subsequent fine-level smoothing damps them, even though Band~1 low-frequency error drops substantially ($43.0\%$ vs.\ $12.7\%$ for \texttt{BPX} and $0.4\%$ for \texttt{L-BFGS}). Learning cuts unlearned BPX's mid-band amplification by $4\times$, but this seam-jump amplification directly explains why single-pass iteration counts grow with resolution in Table~\ref{tab:scaling}.

\begin{figure}[t]
  \centering
  \includegraphics[width=0.92\columnwidth]{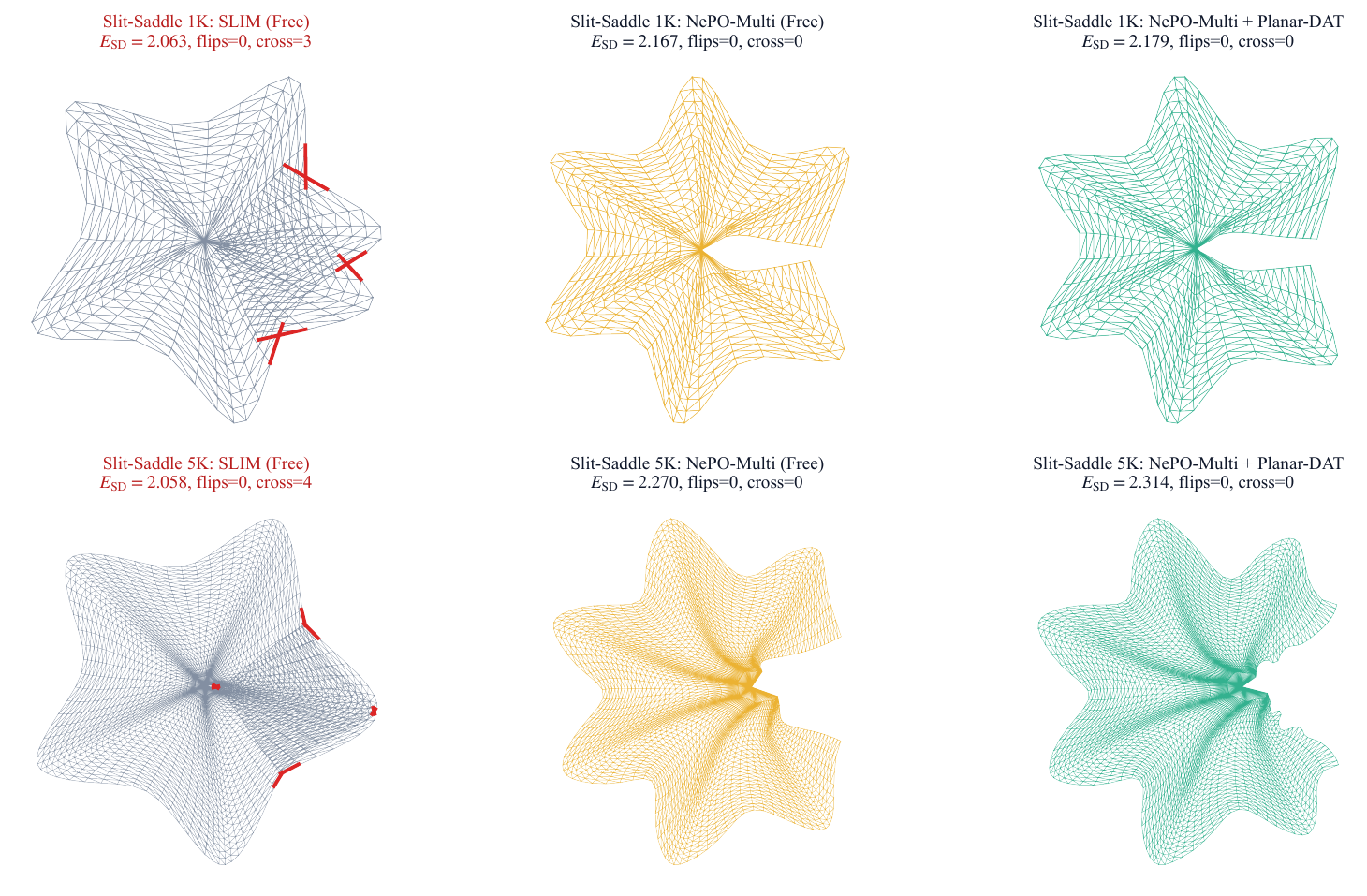}
  \caption{\textbf{Boundary-Bijective Parameterization via 2D Planar-DAT.} Unconstrained \texttt{SLIM (Free)} overlaps opposite slit boundaries ($3$ crossings at $1\text{K}$, $4$ at $5\text{K}$). Pairing cubic boundary repulsion with 2D Planar-DAT keeps \textbf{NePO-Multi+DAT} flip-free and crossing-free without an ambient scaffold mesh.}
  \Description{Six UV wireframes comparing SLIM Free, NePO-Multi Free, and NePO-Multi plus Planar-DAT on Slit-Saddle 1K and 5K.}
  \label{fig:bijectivity}
\end{figure}

\begin{table}[t]
  \centering
  \caption{Boundary bijectivity on unseen \texttt{Slit-Saddle} ($1\text{K}, 5\text{K}$) and \texttt{C-Shape} ($1\text{K}$), comparing unconstrained SLIM, Smith--Schaefer-style boundary-barrier SLIM (\texttt{SLIM+Barrier-LS}), Jiang-style ambient Delaunay scaffold (\texttt{SLIM+Scaffold}), and our scaffold-free \texttt{NePO-Multi+DAT}. Lower pure $E_{\mathrm{SD}}$ with $0$ flips and $0$ crossings is better.}
  \label{tab:bijectivity}
  \footnotesize
  \setlength{\tabcolsep}{2.8pt}
  \resizebox{\columnwidth}{!}{%
  \begin{tabular}{@{}l rrrrr@{}}
    \toprule
    \textbf{Variant} & \textbf{Pure $E_{\mathrm{SD}}$} & \textbf{Time (ms)} & \textbf{Flips} & \textbf{Cross.} & \textbf{SG} \\
    \midrule
    \multicolumn{6}{@{}l}{\emph{Slit-Saddle 1K} (unseen curved slit with negative Gaussian curvature)} \\
    SLIM Free & 2.0628 & 205.8 & 0 & \textbf{3} & 0 \\
    SLIM + Barrier-LS~\cite{smith2015bijective} & \textbf{2.1296} & \textbf{215.1} & \textbf{0} & \textbf{0} & 0 \\
    SLIM + Scaffold~\cite{jiang2017simplicial}$^\dagger$ & 2.1486 & 196.7 & 0 & 2$^\dagger$ & 0 \\
    NePO-Multi Free & 2.1696 & 1960.0 & 0 & 0 & 5 \\
    \textbf{NePO-Multi + Planar-DAT} & 2.1574 & 5881.0 & \textbf{0} & \textbf{0} & 14 \\
    \midrule
    \multicolumn{6}{@{}l}{\emph{Slit-Saddle 5K}} \\
    SLIM Free & 2.0576 & 913.7 & 0 & \textbf{4} & 0 \\
    SLIM + Barrier-LS~\cite{smith2015bijective} & \textbf{2.1505} & 1025.0 & \textbf{0} & \textbf{0} & 0 \\
    SLIM + Scaffold~\cite{jiang2017simplicial} & 2.3605 & \textbf{936.0} & \textbf{0} & \textbf{0} & 0 \\
    NePO-Multi Free & 2.2707 & 2467.6 & 0 & 0 & 1 \\
    \textbf{NePO-Multi + Planar-DAT} & 2.3127 & 5324.0 & \textbf{0} & \textbf{0} & 0 \\
    \midrule
    \multicolumn{6}{@{}l}{\emph{C-Shape 1K} (strong concavity near tips)} \\
    SLIM Free & 2.0131 & 118.9 & 0 & 0 & 0 \\
    SLIM + Barrier-LS~\cite{smith2015bijective} & \textbf{2.0070} & 168.0 & \textbf{0} & \textbf{0} & 0 \\
    SLIM + Scaffold~\cite{jiang2017simplicial} & 2.0318 & \textbf{106.0} & \textbf{0} & \textbf{0} & 0 \\
    NePO-Multi Free & 2.0047 & 1837.5 & 0 & 0 & 0 \\
    \textbf{NePO-Multi + Planar-DAT} & 2.2692 & 17614.0 & \textbf{0} & \textbf{0} & 85 \\
    \bottomrule
  \end{tabular}}
\end{table}

\subsection{Boundary-Bijective Parameterization (2D Planar-DAT)}
\label{sec:exp_bij}
Figure~\ref{fig:bijectivity} and Table~\ref{tab:bijectivity} evaluate global boundary injectivity on unseen non-convex \texttt{Slit-Saddle} ($1\text{K}, 5\text{K}$) and \texttt{C-Shape} ($1\text{K}$) surfaces against two dedicated literature baselines: \texttt{SLIM+Barrier-LS} (Smith--Schaefer-style~\cite{smith2015bijective} cubic boundary repulsion with exact global 2D CCD line search) and \texttt{SLIM+Scaffold} (Jiang-style~\cite{jiang2017simplicial} ambient exterior Delaunay triangulation with dynamic retriangulation). Unconstrained SLIM overlaps opposite slit edges ($3$ crossings at $1\text{K}$, $4$ at $5\text{K}$). Pairing cubic boundary repulsion with 2D Planar-DAT keeps \texttt{NePO-Multi+DAT} flip-free and crossing-free across all three shapes without constructing an ambient mesh ($E_{\mathrm{SD}} = 2.3127$ on \texttt{Slit-Saddle 5K} with $0$ safeguards, slightly lower pure distortion than our \texttt{SLIM+Scaffold} implementation at $2.3605$). On these $1\text{K}\text{--}5\text{K}$ meshes, CPU direct \texttt{SLIM+Barrier-LS} achieves both lower distortion ($2.1296\text{--}2.1505$) and faster runtime ($0.17\text{--}1.03\text{ s}$); $^\dagger$note that on the narrow $1\text{K}$ slit, unconstrained exterior Delaunay requires constrained boundary recovery (e.g., Triangle) to prevent $2$ slit-spanning edges.

\begin{figure*}[t]
  \centering
  \includegraphics[width=0.92\textwidth]{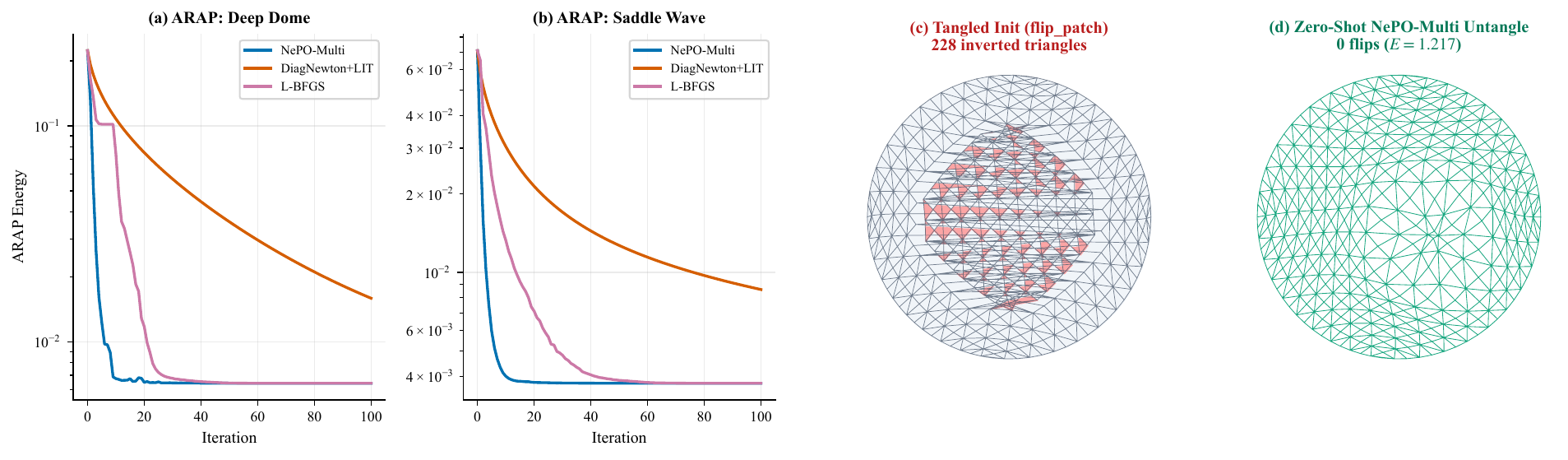}
  \caption{\textbf{Zero-Shot Energy Generalization.} (a--b) ARAP optimization on \texttt{Deep Dome} and \texttt{Saddle Wave}: NePO-Multi converges faster per step than L-BFGS and DiagNewton+LIT without retraining. (c--d) Fixed-boundary foldover recovery from a $228$-triangle inverted \texttt{flip\_patch}: NePO-Multi unfolds all triangles ($0$ flips), whereas \texttt{DiagNewton+LIT} hits NaN ($179$ flips) and \texttt{L-BFGS} diverges ($118$ flips).}
  \Description{Two ARAP convergence plots and two wireframe panels illustrating foldover untangling from 228 inverted triangles down to zero flips.}
  \label{fig:zeroshot}
\end{figure*}

\begin{table}[t]
  \centering
  \caption{Zero-shot ARAP minimization ($100$ iters) and fixed-boundary Garanzha untangling ($120\text{--}200$ iters, $\epsilon: 0.15 \to 10^{-3}$), including real LIM \texttt{2d\_simple} disks~\cite{du2020lifting}.}
  \label{tab:zeroshot}
  \footnotesize
  \setlength{\tabcolsep}{3.0pt}
  \resizebox{\columnwidth}{!}{%
  \begin{tabular}{@{}ll rrrr@{}}
    \toprule
    \textbf{Task / Mesh} & \textbf{Method} & \textbf{$E_0$} & \textbf{$E_{\mathrm{fin}}$} & \textbf{Time (ms)} & \textbf{Flips (SG)} \\
    \midrule
    \multirow{3}{*}{ARAP Deep Dome} & \textbf{NePO-Multi} & 0.2233 & \textbf{0.0064} & 1828.6 & 0 (9) \\
     & DiagNewton & 0.2233 & 0.0159 & 376.1 & 0 (0) \\
     & L-BFGS & 0.2233 & \textbf{0.0064} & 936.3 & 0 (0) \\
    \midrule
    \multirow{3}{*}{ARAP Ogre (40K)} & \textbf{NePO-Multi} & 0.5261 & \textbf{0.1079} & 6002.2 & 0 (0) \\
     & DiagNewton & 0.5261 & 0.1730 & 1824.6 & 0 (0) \\
     & L-BFGS & 0.5261 & 0.5068 & 6236.9 & 0 (0) \\
    \midrule
    \multirow{3}{*}{\shortstack[l]{Untangle \texttt{flip\_patch}\\(init $228$ flips)}} & \textbf{NePO-Multi} & 84.67 & \textbf{1.2171} & 2647.6 & \textbf{0} (28) \\
     & DiagNewton & 84.67 & nan & 391.3 & 179 (0) \\
     & L-BFGS & 84.67 & 185489.28 & 1622.1 & 118 (0) \\
    \midrule
    \multirow{3}{*}{\shortstack[l]{LIM \texttt{Lshape}~\cite{du2020lifting}\\(init $102$ flips)}} & \textbf{NePO-Multi} & --- & valid & 1990.0 & \textbf{0} \\
     & ExactGalBPX / DiagN & --- & invalid & --- & 11 / 39 \\
     & L-BFGS & --- & valid & --- & \textbf{0} \\
    \midrule
    \multirow{3}{*}{\shortstack[l]{LIM \texttt{WeberZorin14\_19}\\($4.0\text{K}$ F, init $278$ flips)}} & \textbf{NePO-Multi} & --- & partial & 4243.0 & 131 \\
     & ExactGalBPX / DiagN & --- & partial & --- & 223 / 261 \\
     & L-BFGS & --- & \textbf{valid} & --- & \textbf{0} \\
    \bottomrule
  \end{tabular}}
\end{table}

\subsection{Zero-Shot ARAP and Foldover Untangling}
\label{sec:exp_zeroshot}
Trained solely on free-boundary Symmetric Dirichlet, NePO-Multi transfers zero-shot to ARAP and fixed-boundary Garanzha untangling (Figure~\ref{fig:zeroshot}, Table~\ref{tab:zeroshot}). On ARAP, it matches \texttt{L-BFGS} on \texttt{Deep Dome} ($0.0064$) and \texttt{Saddle Wave} ($0.0038$) in fewer iterations and reaches $0.1079$ on \texttt{Ogre (40K)} ($0$ safeguards) versus $0.1730$ (\texttt{DiagNewton}) and $0.5068$ (\texttt{L-BFGS}). On untangling, it recovers $0$ flips on \texttt{flip\_patch} ($228\to 0$) and on $3/4$ valid disk problems in LIM \texttt{2d\_simple}~\cite{du2020lifting} (\texttt{Lshape} $102\to 0$, \texttt{WeberZorin14\_fig20} $27\to 0$, \texttt{cross} $41\to 0$). On $4\text{K}$-face \texttt{WeberZorin14\_fig19} ($278\to 131$ flips vs.\ $223$ for \texttt{BPX} and $261$ for \texttt{DiagN}) and i.i.d.\ vertex noise ($284\to 32$), residual flips remain because inverted states are absent from training.

\subsection{Controlled Ablations}
\label{sec:exp_ablation}
Table~\ref{tab:ablation} isolates each architectural component over $100$-iteration trajectories on four demanding meshes (\texttt{Peaks 20K}, \texttt{Bunny 18K}, \texttt{Ogre 40K}, and \texttt{Bunny Cut 32K}), matching Table~\ref{tab:real_meshes} $E@100$ values identically. Removing multilevel coarsening (\texttt{NePO-Single}), replacing seam-triangle diagonal Hessians with summed fine Hessians (\texttt{No Seam-Gal.}), or removing temporal history (\texttt{No History}) consistently degrades final energy across all four meshes. On \texttt{Bunny 18K}, \texttt{ExactGalBPX} stops at $615.56$, \texttt{NePO-Single} at $418.34$, \texttt{No Seam-Gal.} at $100.74$, \texttt{No History} at $99.83$, \texttt{No SO(2)} at $47.64$, and full \texttt{NePO-Multi} reaches $34.86$. Because our canonical-frame architecture is strictly $\SOtwo$-equivariant by construction, random $\SOtwo$ training augmentation is mathematically redundant up to FP32 scatter rounding; consequently, \texttt{No $\SOtwo$ Augmentation} performs comparably to \texttt{Full} within run-to-run variance on smooth meshes (\texttt{Peaks 20K}: $3.019$ vs.\ $3.040$; \texttt{Bunny Cut}: $3.024$ vs.\ $3.131$) while providing mild regularization on singular \texttt{Bunny 18K} ($47.64$ vs.\ $34.86$).

\begin{table}[t]
  \centering
  \caption{Controlled ablation study ($100$ iterations, $0$ flips in every run; real-mesh \texttt{NePO-Multi} $E_{\mathrm{fin}}$ matches Table~\ref{tab:real_meshes} $E@100$ identically).}
  \label{tab:ablation}
  \footnotesize
  \setlength{\tabcolsep}{2.4pt}
  \resizebox{\columnwidth}{!}{%
  \begin{tabular}{@{}l rr rr rr rr@{}}
    \toprule
    \textbf{Variant} & \multicolumn{2}{c}{\textbf{Peaks 20K}} & \multicolumn{2}{c}{\textbf{Bunny 18K}} & \multicolumn{2}{c}{\textbf{Ogre 40K}} & \multicolumn{2}{c}{\textbf{Bunny Cut 32K}} \\
    \cmidrule(lr){2-3} \cmidrule(lr){4-5} \cmidrule(lr){6-7} \cmidrule(lr){8-9}
     & $E_{\mathrm{fin}}$ & SG & $E_{\mathrm{fin}}$ & SG & $E_{\mathrm{fin}}$ & SG & $E_{\mathrm{fin}}$ & SG \\
    \midrule
    ExactGalBPX (unlearned) & 3.289 & 0 & 615.56 & 0 & 4.276 & 0 & 18.358 & 0 \\
    NeDO2D (1-hop, RMS) & 3.087 & 7 & 166.24 & 25 & 5.534 & 13 & 18.526 & 21 \\
    NePO-Single (1-hop, $H^{-\frac{1}{2}}$) & 3.475 & 41 & 418.34 & 49 & 3.236 & 67 & 30.651 & 68 \\
    No Seam-Gal.\ ($\sum H_i$) & 3.246 & 0 & 100.74 & 0 & 3.123 & 2 & 4.539 & 5 \\
    No History ($k_{\mathrm{his}}=0$) & 3.088 & 0 & 99.83 & 0 & 2.663 & 0 & 3.950 & 0 \\
    No $\SOtwo$ Augmentation & \textbf{3.019} & 1 & 47.64 & 0 & 2.515 & 3 & \textbf{3.024} & 0 \\
    \textbf{NePO-Multi (Full)} & 3.040 & 1 & \textbf{34.86} & 0 & \textbf{2.498} & 6 & 3.131 & 1 \\
    \bottomrule
  \end{tabular}}
\end{table}

\section{Limitations, Boundary Analyses, and Future Work}
\label{sec:limitations}

\paragraph{Wall-Clock Gap vs.\ Supernodal Direct Solvers and Learned Preconditioners.}
On 2D disks up to $250\text{K}$ faces, multithreaded supernodal CPU Cholesky (\texttt{Accelerate METIS}) remains faster in wall-clock T2T than both eager-PyTorch \texttt{PN-PCG (Seam-BPX)} ($0.80\text{ s}$ vs.\ $2.92\text{ s}$ at $250\text{K}$) and single-pass \texttt{NePO-Multi} ($20.17\text{ s}$), because Python dispatch adds $\sim 26\text{ ms/iter}$ overhead and single-pass diagonal BPX requires more iterations at high resolution ($7 \to 108$). We also tested deploying a lightweight ($12.9\text{K}$-parameter) amortized learned SPD multilevel preconditioner directly inside 2D \texttt{PN-PCG} (trained with exact $A$-norm quadratic PCG loss): although it improved quadratic energy per step during training, neural inference overhead prevented it from beating unlearned \texttt{Seam-BPX} in wall-clock T2T on \emph{Ogre} ($3.14\text{ s}$ vs.\ $2.99\text{ s}$). Fusing SVD, seam-triangle scatter, and GNN layers into native CUDA/Metal kernels (as in~\cite{zhou2026nedo}) is essential to close this dispatch gap.

\paragraph{Boundary Analysis: Extension to 3D Tetrahedral Meshes.}
Because translation invariance holds identically for tetrahedra ($\sum_{a=0}^3 w_{T,a} = \mathbf{0}$), Lemma~\ref{lem:seam_galerkin} generalizes directly to 3D seam-tetrahedron diagonal blocks. To test whether 3D $O(N^2)$ Cholesky fill-in creates an immediate win for translation-only diagonal BPX, we benchmarked 3D \texttt{Seam-Tet} against \texttt{PN + Accelerate METIS}, \texttt{3D Jacobi}, and GPU Multilevel Additive Schwarz (\texttt{3D MAS}~\cite{wu2022gpu}, exact $24\times 24$ intra-cluster Cholesky blocks) across $10$ hard unstructured and structured tetrahedral meshes ($100\text{K}\text{--}859\text{K}$ tets, $1.01\times E^*$ target, pure-GPU $3\times 3$ SVD). \texttt{3D Seam-Tet} trailed \texttt{Accelerate METIS} on $9/10$ meshes (median $0.42\times$, winning only on an $859\text{K}$-tet regular block where \texttt{3D Jacobi} was faster at $34.6\text{ s}$ vs.\ $37.9\text{ s}$) and trailed \texttt{3D MAS} on all four complex real shapes (\emph{Spot} $100\text{K}\text{--}550\text{K}$, \emph{Hilbert} $544\text{K}$). The root cause is \emph{rotational locking}: 3D elasticity near-nullspaces include 3 rotational rigid-body modes per cluster that translation-only $3\times 3$ diagonal blocks cannot represent. Extending to 6-DOF rigid-body coarse bases or intra-cluster Schwarz blocks is therefore necessary for 3D volumetric elasticity.

\paragraph{Extreme FP32 Singularities ($E_0 \ge 10^4$) and Untangling.}
When uniform Tutte crushes long protrusions down to $\det J_0 \approx 10^{-7}$ (the $62$ extreme meshes in \citet{liu2018progressive}, \emph{Armadillo}, and \emph{Lucy}), FP32 precision limits and our modest training range ($E_0 \le 50$) leave single-pass FP32 GPU solvers far behind FP64 Cholesky or progressive homotopy methods~\cite{liu2018progressive,shen2019progressive}. Warm-starting with progressive embedding or mixed-precision initialization, adding Garanzha-regularized tangled states to the training pool for dense untangling (\texttt{WeberZorin14\_fig19}), adapting the Planar-DAT repulsion radius $r_c$ to local edge length near sharp concavities (\texttt{C-Shape}), and extending to seamless higher-genus parameterizations with cone and holonomy constraints are promising directions for future work.

\section{Conclusion}
\label{sec:conclusion}

We introduced a matrix-free seam-triangle diagonal Galerkin BPX preconditioner and \textbf{NePO-Multi}, an unsupervised learned multilevel optimizer for injective surface parameterization. By exploiting translation invariance under piecewise-constant aggregation, coarse $2\times 2$ diagonal blocks assemble in $O(F)$ time from seam triangles alone without sparse matrices or interior cluster shear. Benchmarks against C++ direct solvers (\texttt{libigl SimplicialLDLT} and supernodal \texttt{Accelerate METIS}) and matrix-free GPU Krylov baselines (\texttt{Jacobi} and Van\v{e}k \texttt{SA-BPX}) clarify the strengths and boundaries of both formulations: while supernodal CPU Cholesky remains fastest on 2D disks up to $250\text{K}$ faces, within the matrix-free GPU family \texttt{Seam-BPX} consistently beats both \texttt{Jacobi} ($1.7\times\text{--}3.4\times$) and \texttt{SA-BPX} ($1.2\times\text{--}3.2\times$ across $10/10$ benchmarks) with flat outer Newton counts ($4\text{--}6$); meanwhile, single-pass \texttt{NePO-Multi} eliminates the NaN divergence of unlearned BPX across $245$ unseen real meshes, outperforms both line-searched \texttt{PN-PCG} ($15\times$) and \texttt{PN-PCG+LIT} on strongly singular maps, and transfers zero-shot to ARAP, foldover untangling, and scaffold-free boundary bijectivity.

\begin{acks}
This work was developed in collaboration with \textbf{Google Gemini}, which assisted with algorithm exploration, solver implementation, experimental benchmarking, and manuscript preparation. The project page and interactive demo are available at \url{https://zlyfunction.github.io/nepo/}, and the source code is released at \url{https://github.com/zlyfunction/nepo}.
\end{acks}

\bibliographystyle{ACM-Reference-Format}
\bibliography{references}

\end{document}